%% file: cgt_wgd.tex
\documentclass[a4paper,USenglish,cleveref,autoref,thm-restate]{lipics-v2021}
\nolinenumbers
\hideLIPIcs  

\title{Tractability of the Strong and Weak Graph Distance Under Novel Parameterizations} 

\titlerunning{The Strong and Weak Graph Distance Under Novel Parameterizations} 

\author{Maike {Buchin}}{Faculty of Computer Science, Ruhr University Bochum, Germany}{Maike.Buchin@ruhr-uni-bochum.de}{https://orcid.org/0000-0002-3446-4343}{}

\author{Wolf {Kißler}}{Faculty of Computer Science, Ruhr University Bochum, Germany}{Wolf.Kissler@ruhr-uni-bochum.de}{https://orcid.org/0009-0004-5609-5739}{}

\author{Fabian {Kubon}}{Faculty of Computer Science, Ruhr University Bochum, Germany}{Fabian.Kubon@ruhr-uni-bochum.de}{}{}

\authorrunning{M. Buchin, W. Kißler and F. Kubon} 

\Copyright{Maike Buchin, Wolf Kißler and Fabian Kubon} 



\relatedversion{} 

\acknowledgements{The authors thank anonymous reviewers for their feedback, in particular on the complexity of the constraint satisfaction problem. LLMs, in particular Anthropic Claude Opus 5 and 5.5, were used to review the draft and have suggested preliminary ideas for some results. Promising ideas were then carefully examined by the authors. All text (in particular results and proofs) in this work was written and all figures were drawn solely by the authors. The authors accept full responsibility for the correctness of this work.}

\ArticleNo{23}
\usepackage[ruled]{algorithm}
\usepackage{algpseudocode}
\usepackage{fdsymbol}
\usepackage{multirow}

\newcommand{\RR}{\mathbb R}

\newcommand{\dsgd}{\vec{\delta}_{G}}
\newcommand{\usgd}{\delta_{G}}
\newcommand{\dwgd}{\vec{\delta}_{wG}}
\newcommand{\uwgd}{\delta_{wG}}

\newcommand{\dwsgd}{\vec{\delta}_{(w)G}}
\newcommand{\uwsgd}{{\delta}_{(w)G}}
\newcommand{\wvp}{\ensuremath{\mathcal{C}_w}}
\newcommand{\svp}{\ensuremath{\mathcal{C}_s}}
\newcommand{\spr}{\ensuremath{M_e^s}}
\newcommand{\wpr}{\ensuremath{M_e^w}}
\newcommand{\canonicalinstancesgd}{\ensuremath{\mathcal{I}_{\text{sc}}}}
\newcommand{\canonicalinstancewgd}{\ensuremath{\mathcal{I}_{\text{wc}}}}

\newcommand{\hide}[1]{}

\begin{document}

\maketitle

\begin{abstract}
The strong and weak graph distance are distance measures for immersed graphs based on continuous mappings between the graphs. They can be used to compare realworld networks, e.g., two road networks. However, both distances are NP-complete to decide on general immersed graphs. In fact, intractability is known for various restricted cases.
We present several novel preprocessing steps to simplify instances for the decision problem for both distances, and then describe a reduction to the binary constraint satisfaction problem (CSP) that will allow for an XP-time decision algorithm when parameterized in the treewidth of a simplified instance. Our preprocessing is based on observations that some vertices, edges or placements (informally, equivalence classes of mapping options for a vertex) can be disregarded from consideration. The vertices and edges because we can guarantee that there will always exist a feasible mapping option for them if the simplified instance has a mapping, and the placements because we can show that they may never be used in a feasible mapping.

We also describe a simpler backtracking algorithm that decides the problem in XP-time when parameterized in the maximum feedback vertex set size of a connected component of the simplified instance, which can possibly be improved using heuristics. These results improve previous tractability results for nonplanar networks while removing any dimensionality and planarity constraints. We also briefly discuss that previous results for less general instances can potentially be used as subroutines. All our XP algorithms can be understood as FPT algorithms when parameterized in a problem-specific parameter in addition to the treewidth/feedback vertex set size. Furthermore, we extend previous hardness results.
\end{abstract}

\input{sections/introduction}

\input{sections/overview_results}

\section{Structural Properties of Graph Distance Instances} \label{sec:structural_properties}
\input{sections/restricted_instances}

\input{sections/rupture-isolating_vertices}

\input{sections/blocking_tuples}

\input{sections/formulation_as_csp}

\input{sections/tractability_results}

\input{sections/alternative_parameterizations}

\input{sections/conclusion}

\bibliography{cgt_wgd}
\end{document}

%% file: sections/introduction.tex
\section{Introduction} \label{sec:intro}
Embedded and immersed graphs are widely used as representations of geometric networks. Informally, in our notation, an \emph{immersed graph} is a drawing of an abstract graph in $\RR^d$ in which edges may cross and an \emph{embedded graph} is a crossing-free drawing. Often we are interested in comparing two representations of the same or related networks, for instance two representations of the same road network. 

However similarity of geometric graphs can be interpreted and defined in different ways, and several different distances for geometric graphs have been proposed~\cite{graph-sampling,ahmed-path-based,AKITAYA2021101743,alt_matching_planar_maps,cheong_measuring_the_similarity,majhi_distance_measures}. One important aspect of these distance measures are their metric properties, hence~\cite{buchin2023distances} surveys the metric properties of some notable approaches. 

When comparing two graphs, it is often desirable to have a mapping between them. Two measures based on such a continuous mapping are the strong and weak graph distance introduced in~\cite{AKITAYA2021101743}. After mapping one graph onto the other, they measure the strong resp. weak Fréchet distance of mapped edges. As such, they naturally take the embedding as well as the graph structure into account. 

However, even in 2D 
these graph distances are NP-complete to decide and even approximate in various scenarios, cf.~\cite{wgd_walcom_2026}. 
For some special cases in $\RR^2$, tractability of the weak graph distance is known under regularity conditions~\cite{AKITAYA2021101743,wgd_walcom_2026}, most of them assuming (near-)planarity. For the strong graph distance, the only previous tractability results are a polynomial-time algorithm for trees, an XP algorithm for plane graphs when parameterized in the number of faces, and a trivial tractability result when every vertex has a unique mapping option~\cite{AKITAYA2021101743}
. Thus, we are interested in tractable decision algorithms for more cases, especially weaker regularity conditions as well as non-planar and higher-dimensional graphs.

In this work, we consider parameterized approaches for deciding the strong respectively weak graph distance between two immersed graphs in arbitrary dimension.
First, we discuss reducing the search space in multiple ways: Rupture-isolating vertices (\cref{subsec:rupture_isolating_vertices}) and edges (\cref{subsubsec:rupture_isolating_edges}) as well as blocking placements (\cref{subsec:blocking_placement_families}). Informally, a vertex $v$ of the source graph is \emph{rupture-isolating} if it allows first mapping its neighbors arbitrarily, and then mapping $v$ such that its image is consistent with the chosen images of $v$'s neighbors. We present a truncation procedure that reduces a graph to non-rupture-isolating parts, and show that these parts can be mapped consistently iff the entire graph can be mapped consistently. For the weak graph distance, this procedure runs in polynomial time, and for the strong graph distance, it runs in FPT time for a problem-specific parameter (maximum number of placements of a vertex). For the strong graph distance, we furthermore show that deciding whether a vertex is rupture-isolating is coNP-complete in general, which also motivates the FPT algorithm. Analogously, \emph{rupture-isolating edges} are edges that can always be mapped consistently after mapping their endpoints arbitrarily.

Conversely, \emph{blocking placements} are parts of the target graph that can be immediately identified as infeasible mapping options for some vertex of the source graph. Thus, we can discard these blocking placements, leaving us with less options to consider when we construct the mapping between the graphs. Blocking placements can be identified and removed from consideration in polynomial time. We also discuss a generalization of this notion to multiple vertices called \emph{blocking families}, which have interesting properties and may be useful in future decision algorithms.

To decide the strong and weak graph distance for the reduced instance, we then utilize a reduction to binary constraint satisfaction for the truncated graph (\cref{subsec:formulation_as_canonical_csp}). Our algorithm will be in XP, where the exponent is the treewidth of the truncated graph (\cref{subsec:deciding_wgd_using_csp}). If we additionally consider the maximum number of placements (informally, equivalence classes of mapping options) of a vertex of the preprocessed instance as part of the parameter, the algorithm is in FPT. We further show W[1]-hardness when parameterized in the size of $G_1$. We also describe an alternative parameterization based on feedback vertex sets that is slower deterministically but can potentially be improved through heuristics. Inspired by feedback vertex sets, we briefly present another parameterized approach for the weak graph distance in the planar case in which we exhaustively map a set of specific vertices such that the remaining graph fulfills the regularity prerequisites of previous tractability results \cite{AKITAYA2021101743,wgd_walcom_2026}.

\subsection{Preliminaries} \label{subsec:prelim}
The strong and weak graph distance are defined on immersed graphs. In our notation, an \emph{immersion} is (informally) a drawing of a graph in $\RR^d$ that may contain edge crossings, but may not have superimposed vertices or edges overlapping in segments. An \emph{embedding} is a drawing that does not contain crossings, and a \emph{plane graph} is an embedding of a planar graph in $\RR^2$. Cf. \cite{buchin2023distances} for more formal definitions.

In the following, let $G_1 = (V_1, E_1)$ and $G_2 = (V_2, E_2)$ be graphs immersed in $\RR^d$ using straight-line immersions, i.e., edges are immersed as line segments. Also, let $|V_1|=n_1,\ |E_1| = m_1,\ |V_2|=n_2$ and $|E_2|=m_2$. We will slightly abuse notation and refer to the immersions of graphs, edges and vertices using the same notation as for the abstract graphs. 

Next, to formally introduce the graph distances, we give some relevant notation from~\cite{AKITAYA2021101743}. First, we recall the strong and weak Fréchet distance \cite{altgodau}:
\begin{definition}\label{def:frechet}
    Let $s_1, s_2\colon [0,1] \rightarrow \RR^d$ be curves, and let $d(.., ..)$ denote the standard Euclidean metric. The \emph{Fréchet distance} of $s_1$ and $s_2$ is defined by
    \begin{equation*}\label{eq:frechet}
        \delta_{\textit{F}}(s_1,s_2) := \inf_{\alpha, \beta} \max_{t \in [0,1]} d(s_1(\alpha(t)), s_2(\beta(t))),
    \end{equation*}
    where $\alpha, \beta$ range over all non-decreasing continuous self-surjections of $[0,1]$. The \emph{weak Fréchet distance} of $s_1$ and $s_2$ is defined by
    \begin{equation*}\label{eq:weak_frechet}
        \delta_{\textit{wF}}(s_1,s_2) := \inf_{\alpha, \beta} \max_{t \in [0,1]} d(s_1(\alpha(t)), s_2(\beta(t))),
    \end{equation*}
    where $\alpha, \beta$ range over all continuous self-surjections of $[0,1]$ that keep the endpoints fixed.
\end{definition}
That is, the (weak) Fréchet distance is the maximum distance attained between two points visited at the same time by an optimal pair of (non-monotonous) traversals of both curves. A well-known intuitive explanation of the Fréchet distance $\delta_{\textit{F}}$ is that if $s_1, s_2$ are trajectories of a person walking their dog, then $\delta_{\textit{F}}(s_1, s_2)$ is the minimum required leash length, when neither person nor dog are allowed to backtrack along their trajectory. For the weak Fréchet distance, both person and dog would be allowed to backtrack along their respective trajectory.

Next, we define graph mappings, which are continuous mappings between the graphs:
\begin{definition}
    A \emph{graph mapping} $s\colon G_1 \rightarrow G_2$ is a map that maps
    \begin{enumerate}
        \item each vertex $v \in V_1$ to a point $s(v)$ on an edge of $G_2$ and
        \item each edge $\{u, v\} \in E_1$ to a simple path from $s(u)$ to $s(v)$ in $G_2$.
    \end{enumerate}
\end{definition}

\noindent Note that since $s(u)$ and $s(v)$ are not necessarily vertices, the path $s(\{u,v\})$ need not start nor end in a vertex (i.e., it may traverse the first or last edge only partially). However, the path still needs to respect the topology of the graph, that is, may only switch between edges at a vertex, \emph{not} at an intersection.

The strong resp.\ weak graph distance are now defined as the maximum (weak) Fréchet distance between an edge and its image under a (globally) optimal graph mapping:
\begin{definition} \label{def:wgd}
    For immersed graphs $G_1, G_2$, define the \emph{directed (strong) graph distance} as
    \begin{equation*} \label{eq:dsgd}
        \dsgd(G_1, G_2) := \min_{s: G_1 \rightarrow G_2} \max_{e \in E_1} \delta_{F}(e, s(e)),
    \end{equation*}
    and the \emph{directed weak graph distance} as
    \begin{equation*} \label{eq:dwgd}
        \dwgd(G_1, G_2) := \min_{s: G_1 \rightarrow G_2} \max_{e \in E_1} \delta_{wF}(e, s(e)),
    \end{equation*}
    where $s$ ranges over all graph mappings of $G_1$ onto $G_2$ and $e$ and $s(e)$ refer to the corresponding immersions as curves in $\RR^d$.
    
    The \emph{undirected strong graph distance} $\usgd(G_1, G_2)$ resp. \emph{undirected weak graph distance} $\uwgd(G_1, G_2)$ of $G_1$ and $G_2$ are defined as the maximum of the corresponding directed distances:
    \begin{equation*}
        \uwsgd(G_1, G_2) := \max(\dwsgd(G_1, G_2), \dwsgd(G_2, G_1)).
    \end{equation*}
\end{definition}
Throughout this paper, we consider the decision problem for the directed distances, i.e., given immersed graphs $G_1$ and $G_2$ and a threshold $\varepsilon$, we want to decide whether $\dwgd(G_1, G_2) \leq \varepsilon$ resp. whether $\dsgd(G_1, G_2) \leq \varepsilon$. The undirected versions can be decided by deciding both directed distances, whereas computing the distances can be done via a parametric search over the critical values as described in \cite{AKITAYA2021101743}. Next, we outline the general decision algorithm from \cite{AKITAYA2021101743}. For that, we introduce some useful notation and then define placements:

\begin{definition}
\label{def:balls_tubes}
    Let $G=(V, E)$ be a graph immersed in $\RR^d$ and $\varepsilon>0$. For $v \in V$, we denote by $B_\varepsilon(v) := \{x \in \RR ^d \mid d(v,x) \leq \varepsilon\}$
    the closed $\varepsilon$-ball around (the immersion of) $v$. Moreover, for $e \in E$, let
    $T_\varepsilon(e) := \{ x \in \RR^d \mid d(x,e) \leq \varepsilon\}$ denote the closed $\varepsilon$-tube around $e$.
\end{definition}
\begin{definition} \label{def:placements}
    An $\varepsilon$\emph{-placement} of a vertex $v\in V_1$ is a connected component  of $G_2 \cap B_\varepsilon(v)$. A \emph{(strong) $\varepsilon$-(edge-)placement} of an edge $e=\{u,v\} \in E_1$ is a path $P$ in $G_2$ that connects placements of $u$ and $v$, respectively, such that $\delta_{F}(e, P) \leq \varepsilon$. Similarly, a weak $\varepsilon$-placement of $\{u,v\}$ is such a path $P$ such that $\delta_{wF}(e,P) \leq \varepsilon$. A \emph{(weak) $\varepsilon$-placement} of $G_1$ is a graph mapping $s\colon G_1 \rightarrow G_2$ that maps each edge to a (weak) $\varepsilon$-placement. We typically assume that $\varepsilon$ is fixed and omit it from the notation of a placement.
    
    Furthermore, we call a vertex placement $C_v$ \emph{(strongly) valid} if each adjacent vertex $u$ has a placement $C_u$ such that $C_v$ and $C_u$ are connected by a strong $\varepsilon$-placement of $\{u,v\}$. Otherwise, we call the placement \emph{invalid}. Similarly, we call $C_v$ \emph{weakly valid} if each adjacent vertex $u$ has a placement $C_u$ such that $C_v$ and $C_u$ are connected by a weak $\varepsilon$-placement of $\{u,v\}$ and \emph{weakly invalid} otherwise.

    We will call a pair of placements of adjacent vertices that is connected by a (weak) placement of their incident edge \emph{mutually reachable} (within (weak) Fréchet distance $\varepsilon$).
\end{definition}
Similar to graph mappings, note that when we talk about connected components, we always refer to the topology of the graph. By these definitions, a graph mapping $s \colon G_1 \rightarrow G_2$ is a (weak) $\varepsilon$-placement iff $s$ realizes $\dwsgd(G_1, G_2) \leq \varepsilon$. Also, by definition of $\delta_{wF}$, a weak $\varepsilon$-placement of an edge $e$ is simply a path that is entirely contained within $G_2 \cap T_\varepsilon(e)$ and connects the corresponding vertex placements. The general decision algorithm for the strong and weak graph distance as proposed in \cite{AKITAYA2021101743} now proceeds as summarized in \Cref{alg:gda}.

\begin{algorithm}
    \caption{General Decision Algorithm for the Strong/Weak Graph Distance of $G_1, G_2, \varepsilon$ \cite{AKITAYA2021101743}}\label{alg:gda}
    \begin{algorithmic}[1]
        \State Compute vertex placements.
        \State Compute mutual reachability information for vertex placements.
        \State Recursively prune (weakly) invalid placements.
        \State Decide if there exists a (weak) placement for the whole graph $G_1$.
    \end{algorithmic}
\end{algorithm}

\begin{figure}[thbp]
    \centering
    \begin{minipage}[b]{.43\linewidth}
        \centering
        \includegraphics[alt={The graph $G_1$ consists of a cycle in the shape of a triangle with vertices $u,v,w$, where the vertices $u$ and $v$ are closer than $2\varepsilon$ (the balls of radius $\varepsilon$ around them overlap), whereas the vertex $w$ has distance $>2\varepsilon$ to both. The graph $G_2$ also consists of a cycle. It has three edges to the outside of the corresponding edges of $G_1$, but the edges are not adjacent at $w$, but instead connected by an inner path that first visits the intersection of the $\varepsilon$-balls around $u$ and $v$, then excactly one of the balls, the other ball, the intersection again and then the other vertex within $\varepsilon$-distance to $w$. One of the inner edges from the $\varepsilon$-ball around $w$ to the intersection of the balls around $u$ and $v$ is highlighted in orange as an option to place the entire cycle $G_1$ onto.}, scale=.8, page=1]{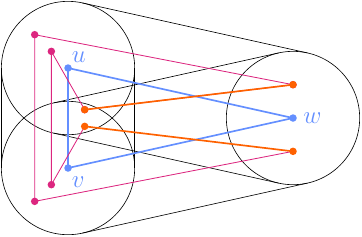}
        \subcaption{Spiky plane graphs $G_1$ and $G_2$}\label{subfig:spiky_graph_basic_illustration}
    \end{minipage}
    \hspace{1cm}
    \begin{minipage}[b]{.42\linewidth}
        \centering
        \includegraphics[alt={The image shows a rectangular graph $G_1$ and a graph $G_2$. $G_2$ almost consists of two nested rectangles, one a slightly scaled-up version of $G_1$, the other a slightly scaled-down version of $G_1$ but towards one side of $G_1$, the edges of $G_2$ connect to the vertices of the other ``rectangle'', making $G_2$ a single nonplanar cycle.}, scale=0.7, page=1]{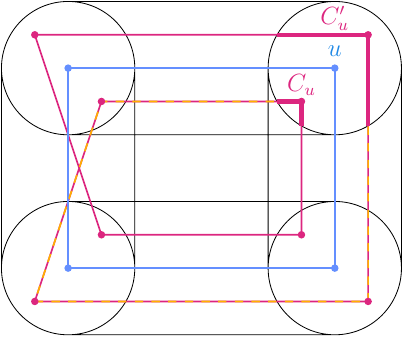}
        \subcaption{Plane graph $G_1$ and immersed graph $G_2$}\label{subfig:immersed_graphs_placements}
    \end{minipage}
    \caption{Graphs $G_1$ (blue) and $G_2$ (red, orange) where no outer placement of $G_1$ onto $G_2$ exists (Figures adapted from \cite{AKITAYA2021101743, wgd_walcom_2026}).
    }
    \label{fig:spikes_crossings_placements}
\end{figure}

In Step 2, we identify for each edge $e = \{u,v\}$ of $G_1$ the pairs of respective placements $C_u$ of $u$ and $C_v$ of $v$ such that there exists a (weak) edge placement of $e$ that connects $C_u$ and $C_v$. For the weak graph distance, these are the pairs of respective placements within the same connected component of $G_2 \cap T_\varepsilon(e)$. A vertex placement is (weakly) valid iff there exists a placement of each adjacent vertex such that the placements are mutually reachable within (weak) Fréchet distance $\leq \varepsilon$. Note that Step~3 needs to be repeated recursively, since a deleted (weakly) invalid placement might have been the last reachable placement of some placement of an adjacent vertex, making that placement (weakly) invalid as well. In the following, when we talk about (weakly) valid placements, we mean only those placements that remain (weakly) valid after running steps 1-3. The authors in \cite{AKITAYA2021101743} provide more details on the algorithm and show that steps 1-3 can be performed in $O(m_1m_2)$ time for general immersed graphs for the weak graph distance, and in $O(m_1m_2^2)$ time for the strong graph distance. However, existence of a (weakly) valid placement for each vertex does not imply existence of a (weak) placement of the whole graph, cf. Fig.~\ref{subfig:immersed_graphs_placements}. Thus, Step~4 is non-trivial, in fact \cite{AKITAYA2021101743} showed that it is NP-complete in general. However, they also show that for the weak graph distance, Step~4 is in fact trivial if both graphs are plane and the embedding of $G_1$ meets the following regularity condition:
\begin{definition} \label{def:spikefree}
    Let $G$ be an immersed graph and $C$ be a simple cycle of $G$. $C$ is called \emph{spike-free} if the shorter side of each bounding box of $C$ has length at least $2\varepsilon$ and, for each three consecutive vertices $u,v,w \in C$, the $\varepsilon$-ball around $u$ does not intersect the $\varepsilon$-tube around the edge $\{v,w\}$.
    $G$ is called \emph{spike-free} if each simple cycle of $G$ is spike-free.
\end{definition}
If both graphs are plane and $G_1$ is spike-free, its cycles (if locally placeable) may always be placed ``outward'', guaranteeing both the existence of consistent weak placements for each cycle and the compatibility of these weak placements of adjacent cycles. \Cref{fig:spikes_crossings_placements} (adapted from \cite{AKITAYA2021101743,wgd_walcom_2026}) shows two examples where the proof from \cite{AKITAYA2021101743} does not apply: In Fig.~\ref{subfig:spiky_graph_basic_illustration}, the whole spiky cycle $G_1$ can be placed on either of the orange edges, but cannot be placed ``outward''. Fig.~\ref{subfig:immersed_graphs_placements} shows a plane graph $G_1$ and an immersed graph $G_2$. Although every vertex of $G_1$ has exactly two placements, which would all be considered weakly valid, the cycle cannot be placed: After traversing the placement of the cycle starting in any placement of a vertex, we necessarily end up at the opposite placement of that vertex (illustrated by the dashed yellow path), and thus we cannot construct a consistent weak placement.

The authors in \cite{wgd_walcom_2026} present some additional tractability results, some based on the following stronger version of spike-freeness for graphs with crossings:
\begin{definition} \label{def:strongly_spike_free}
    Let $G=(V, E)$ be an immersed graph and $C$ be a simple cycle of $G$. We say that $C$ is \emph{strongly spike-free} if $C$ is spike-free (cf. \Cref{def:spikefree}) and for any edge $e=\{u_1, u_2\}$ of $C$ and all edges $e'=\{v_1, v_2\}$ in $E$ that intersect $e$, $B_\varepsilon(u_i) \cap T_\varepsilon(e')=B_\varepsilon(v_j) \cap T_\varepsilon(e)=\emptyset$ for $i,j \in \{1,2\}$.
    $G$ is \emph{strongly spike-free} if each simple cycle of $G$ is strongly spike-free. 
\end{definition}

\subsubsection{Parameterized Algorithms}
Here, we recall some notions that we will need for our parameterized tractability and intractability results. Recall that a \emph{parameterized computational problem} is a tuple $(X, k)$, where $X$ is an instance of a (non-parameterized) underlying problem, and $k$ is an additionally given \emph{parameter}. Recall that for a parameter $k$, a function $f(n,k)$ has \emph{fpt-like growth in $k$} if $f(n,k)=O(g(k) \cdot n^d)$, where $d$ is a fixed constant, and $g(k)$ is a computable function in $k$. In other words, if we fix some value $k_0$ for $k$, then $f(n,k_0)=O(n^d)$ has polynomial growth, and the degree does not depend on $k$. An algorithm whose running time has an fpt-like growth based on some parameter $k$ is called an \emph{FPT algorithm in} $k$. Problems for which there exists an FPT algorithm are called \emph{fixed-parameter tractable}, and we denote by FPT the class of all fixed-parameter tractable parameterized problems.

Conversely, if $f(n,k)=O(n^{g(k)})$ for some computable function $g(k)$, we say that $f(n,k)$ has \emph{XP-like growth when parameterized in $k$}, and an algorithm whose time bound has XP-like growth in $k$ is called an \emph{XP algorithm in $k$}. XP also denotes the class of all parameterized problems solvable by an XP algorithm. Similar to the above observation for FPT algorithms, an XP algorithm has polynomial running time when $k$ is fixed, but other than in FPT algorithms, the degree of the polynomial may depend on $k$.

Since \cref{thm:hardness_wgd_size_g1} shows W[1]-hardness, recall that W[1] is a parameterized complexity class which is often used in intractability results. Some of the best-known W[1]-complete problems include the Clique or Independent Set problem, parameterized in the solution size.

Recall the definitions of tree decompositions and treewidth of a graph (cf., e.g., \cite{bodlaender_tree_decompositions}):
\begin{definition}
    Let $G=(V,E)$ be a graph. A \emph{tree decomposition} of $G$ is a pair $(T, B)$, where $T$ is a tree with vertex set $V_T=\{v_1, \dots, v_t\}$, and $B=\{B_1, \dots, B_t\}$ is a family of subsets $B_i \subseteq V$ that we call \emph{bags}, and such that:
    \begin{enumerate}
        \item $V = \bigcup_{i=1}^t B_i$.
        \item For each edge $\{u,v\} \in E$, there exists a bag $B_i$ such that $u \in B_i$ and $v \in B_i$.
        \item If we associate each vertex of the tree $v_i$ with the bag $B_i$, then for each vertex $v \in V$, the set of bags that contain $v$ induce a connected subgraph of $T$.
    \end{enumerate}
    The \emph{width} of a tree decomposition is defined via $\max\{|B_i|-1 \mid B_i \in B\}$, and the \emph{treewidth} of $G$, denoted $\textit{tw}(G)$, is the minimum width of a tree decomposition of $G$.
\end{definition}
Tree decompositions and treewidth are regularly used in parameterized tractability results. In particular, finding a minimum-width tree decomposition (and thus computing the treewidth of the graph) is fixed-parameter tractable (in its size), cf.~\cite{bodlaender_tree_decompositions}. The treewidth of a graph can be understood as a measure of how far the graph is from being a tree, and as such it is often useful as a parameter for problems that are easier to solve on trees than on general graphs.

Another often used parameter is the feedback vertex set size of a graph. Recall that a \emph{feedback vertex set} (fvs) of a graph $G=(V,E)$ is a subset $\kappa \subseteq V$ such that after removing the vertices of $\kappa$ from $V$, the remaining induced graph $G[V\backslash \kappa]$ is acyclic. The \emph{fvs size} of $G$ is the minimum cardinality of a feedback vertex set of $G$. Note that the treewidth of a graph is at most its fvs size plus one.

Finally, recall the definition of binary constraint satisfaction problems:
\begin{definition} \label{def:csp}
    A \emph{binary constraint satisfaction problem} (CSP) is defined by a triple $\mathcal{P}=(X, D, R)$, where $X = \{x_1, \dots, x_n\}$ is a set of \emph{variables}, $D=\{D_1, \dots, D_n\}$ is a set of \emph{domains}, and $R=\{R_1, \dots, R_m\}$ is a set of \emph{constraints}, such that for each $R_i$, there are two indices $i_1$, $i_2$ such that $R_i \subseteq D_{i_1} \times D_{i_2}$.

    We call a function $\alpha$ that assigns each $x_i \in X$ a value from its domain $D_i$ an \emph{assignment} for $\mathcal{P}$, and we call an assignment \emph{satisfying} if for each constraint $R_i$ on $i_1$, $i_2$, it holds that $(\alpha(x_{i_1}), \alpha(x_{i_2})) \in R_{i}$. We say that $\mathcal{P}$ is \emph{satisfiable} if there is a satisfying assignment for $\mathcal{P}$.

    Lastly, let $G_\mathcal{P}$ denote the \emph{primal graph} of $\mathcal{P}$ in which each variable is a vertex, and there is an edge between a pair of vertices iff there is a constraint on these two vertices.
\end{definition}

%% file: sections/overview_results.tex
\subsection{Overview of (in)tractability results}
\cref{tab:overview_complexity_dwgd,tab:overview_complexity_dsgd} summarize tractability and intractability results for deciding the weak resp. strong graph distance in various scenarios. In the tables, $\ell$ is the maximum number of remaining placements per vertex after the corresponding preprocessing, and $\text{tw}$ is the treewidth of the remaining subgraph of $G_1$ after the preprocessing. In general, $\ell$ can be in $\Theta(m_2)$ and $\text{tw}$ can be the treewidth of $G_1$ (which can be $\Theta(n_1)$ for general nonplanar graphs and $\Theta(\sqrt {n_1})$ even if $G_1$ is a planar graph, e.g. a grid graph, which is common for road networks), but in realistic inputs, we expect both parameters to be significantly smaller after our preprocessing. Thus it makes sense to consider our tractability results both as FPT results when $\ell$ is part of the parameter, and as XP results when it is not. In the results from~\cite{wgd_walcom_2026} in \cref{tab:overview_complexity_dwgd}, $k_2$ is the number of edge crossings of $G_2$ and $\gamma$ is the maximum number of edges of $G_1$ that are $\varepsilon$-close to any crossing of $G_2$.  Crossing-dependent placements \cite{wgd_walcom_2026} are (intuitively) vertex placements that are weakly valid, but whose validity depends on mapping some incident edge ``through'' a crossing. For the definitions of (strong) spike-freeness, refer to \cref{def:spikefree,def:strongly_spike_free}, and for spike deletion sets, refer to \cref{subsec:parameterization_spike_deletion}.

As described above, \cref{sec:structural_properties} discusses our preprocessing as well as the reduction to binary CSP. \cref{sec:tractability_results} describes our tractability results. Since all our preprocessing steps are heuristics that may be better suited to some inputs than others, our tractability results are phrased independently of the chosen preprocessing steps.

\begin{table}[h]
    \begin{threeparttable}[b]
        \begin{tabular}{c|c|c|c|c|c|c}
            & \multicolumn{2}{c|}{Planarity} & &  & &\\
            $d$ & \ $G_1$ \ & \ $G_2$ \ & Properties & Parameter & Complexity & Source\\
            \hline\hline
            2 & $\checkmark$ & $\checkmark$ & $G_1$ is spike-free & & P & \cite{AKITAYA2021101743} \\
            
            any & - & - & $G_1$ is a tree & & P & \cite{AKITAYA2021101743} \\
        
            any & - & - & $\ell \leq 1$ & & P & \cite{AKITAYA2021101743} \\
            
            2 & - & $\checkmark$ & $G_1$ is strongly spike-free & & P & \cite{wgd_walcom_2026}\\
            
            2 & - & - & $G_1$ is strongly spike-free & $\gamma$, $k_2$ & FPT & \cite{wgd_walcom_2026}\\
            
            2 & - & - & $G_1$ is strongly spike-free & $\prod$\#c.d.\,placements & FPT  & \cite{wgd_walcom_2026}\\
            
            any & - & - & & $\text{tw}$ & XP & \bf Thm. \ref{thm:wgd_fpt_tw_l}\\
        
            any & - & - & & $\ell$, $\text{tw}$ & FPT & \bf Thm. \ref{thm:wgd_fpt_tw_l}\\
            
            2 & $\checkmark$ & $\checkmark$ & $S$ is spike del.\ set of $G_1$ & $|S|$ & XP & \bf Thm. \ref{thm:spike_deletion_set_fpt}\\
        
            2 & $\checkmark$ & $\checkmark$ & $S$ is spike del.\ set of $G_1$ & $\ell$, $|S|$ & FPT & \bf Thm. \ref{thm:spike_deletion_set_fpt}\\

            any & - & - & $\ell \leq 2$ & & P & \bf Lem. \ref{lem:special_ptime_case_2_placements_wgd}\\
            
            \hline
            
            $\geq 2$ & - & - & & & NP-C & \cite{AKITAYA2021101743} \\
            
            $\geq 2$ & $\checkmark$ & - & $G_1$ is spike-free & & NP-C\tnote{2} & \cite{wgd_walcom_2026}\\
            
            $\geq 3$ & $\checkmark$ & $\checkmark$ & $G_1$ is spike-free & & NP-C\tnote{2} & \cite{wgd_walcom_2026}\\
            
            $\geq 2$ & - & - & $G_1$ is spike-free& $|G_2|$ & paraNP-C\tnote{2}& \cite{wgd_walcom_2026}\\
        
            $\geq 2$ & $\checkmark$ & $\checkmark$ & & & NP-C\tnote{1} & \cite{wgd_walcom_2026}\\
            
            $\geq 2$ & - & - & $G_1$ is spike-free & $|G_1|$ & W[1]-hard\tnote{2} & \bf Thm. \ref{thm:hardness_wgd_size_g1}
        \end{tabular}
        \caption{Overview of the complexity of deciding $\dwgd(G_1, G_2)$ in different scenarios}
        \label{tab:overview_complexity_dwgd}
    \end{threeparttable}
\end{table}

\begin{table}[h!]
    \begin{threeparttable}[b]
        \begin{tabular}{c|c|c|c|c|c|c}
        & \multicolumn{2}{c|}{Planarity} & &  & &\\
        $d$ & \ $G_1$ \ & \ $G_2$ \ & Properties & Parameter & Complexity & Source\\
        \hline\hline
        any & - & - & $G_1$ is a tree & & P & \cite{AKITAYA2021101743} \\
        
        2 & $\checkmark$ & $\checkmark$ & & $\#$faces of $G_1$ & XP & \cite{AKITAYA2021101743} \\

        any & - & - & $\ell \leq 1$ & & P & \cite{AKITAYA2021101743} \\
        
        any & - & - & & $\text{tw}$ & XP & \bf Thm. \ref{thm:wgd_fpt_tw_l}\\
    
        any & - & - & & $\ell$, $\text{tw}$ & FPT & \bf Thm. \ref{thm:wgd_fpt_tw_l}\\
        
        any & - & - & $\ell \leq 2$ & & P & \bf Lem. \ref{lem:special_ptime_case_2_placements_wgd}\\
        
        \hline
        
        $\geq 2$ & $\checkmark$ & $\checkmark$ & $G_1$ is spike-free & & NP-C\tnote{1} & \cite{AKITAYA2021101743} \\
        
        $\geq 2$ & $\checkmark$ & - & $G_1$ is spike-free & & NP-C\tnote{2} & \cite{wgd_walcom_2026}\\
        
        $\geq 3$ & $\checkmark$ & $\checkmark$ & $G_1$ is spike-free & & NP-C\tnote{2} & \cite{wgd_walcom_2026}\\
        
        $\geq 2$ & - & - & $G_1$ is spike-free& $|G_2|$ & paraNP-C\tnote{2}& \cite{wgd_walcom_2026}\\
        
        $\geq 2$ & - & - & $G_1$ is spike-free & $|G_1|$ & W[1]-hard\tnote{2} & \bf Thm. \ref{thm:hardness_wgd_size_g1}
        \end{tabular}
        \begin{tablenotes}
            \item [1] Hardness holds even for $\alpha$-approximation up to $1 \leq \alpha \leq 1.10566$.
            \item [2] Hardness holds even for $\alpha$-approximation up to any constant $\alpha \geq 1$.
        \end{tablenotes}
        \caption{Overview of the complexity of deciding $\dsgd(G_1, G_2)$ in different scenarios}
        \label{tab:overview_complexity_dsgd}
    \end{threeparttable}
\end{table}

%% file: sections/restricted_instances.tex
In this section, we discuss multiple novel structural insights into deciding the strong resp.\ weak graph distance: First, rupture-isolating vertices and edges, which can be disregarded since we can guarantee that we can consistently place them last if we are able to place the remaining graph. Second, we introduce the notion of blocking (families of) placements, which can also be disregarded, since we can guarantee that they can never be part of a consistent graph placement. Third, we show that a strong/weak graph distance decision instance can be rephrased as a binary constraint satisfaction problem (CSP) that is satisfiable iff the distance is at most the given threshold. That is, we reverse the reduction from binary CSP to the strong/weak graph distance from \cite[Theorem 2]{AKITAYA2021101743}.

While the first two are preprocessing steps that can simplify an instance before running exhaustive decision procedures, the canonical CSP formulation can also be performed on such restricted instances. As such, it makes sense to preface this by formalizing what we mean by restricting an instance. To this end, we first introduce the following useful notation:

\begin{definition} \label{def:placement_sets}
    Let $G_1, G_2$ be immersed graphs, $\varepsilon > 0$, and let $v \in V_1$. We denote the set of all valid placements of $v$ by $\svp(v)$, and the set of all weakly valid placements of $v$ by $\wvp(v)$.
\end{definition}

\begin{definition} \label{def:placement_components}
    Let $G_1$, $G_2$ be immersed graphs and $\varepsilon > 0$. For each $e=\{u,v\} \in E_1$, we define the \emph{strong placement relation} $\spr$ as the binary relation on $\svp(u) \times \svp(v)$ that is induced by mutual reachability through strong placements of $e$. Likewise, we define the \emph{weak placement relation} $\wpr$ as the binary relation on $\wvp(u) \times \wvp(v)$ that is induced by mutual reachability through weak placements of $e$.

    Further, for each edge $e = \{u,v\}$ of $G_1$, we define a \emph{placement component} as a connected component $Z$ of $G_2 \cap T_\varepsilon(e)$ that contains at least one weakly valid placement of $u$ and $v$ each. We denote the set of all placement components of $e$ as $\mathcal{Z}(e)$.
\end{definition}
To ensure the relations $\spr$ and $\wpr$ are well-defined, we may fix an arbitrary linear order on $V_1$ and always consider the placements of the smaller vertex (w.r.t. the linear order) first. For conciseness, we will omit this consideration in the following and always allow these reachability relations to be reversed as needed.

We often refer to a placement (resp. placement component) of a vertex $v$ (resp. edge $e$) by $C_v$ (resp. $Z_e$). For the weak graph distance, we recall that a path connecting two vertex placements has a weak Fréchet distance at most $\varepsilon$ to $e$ iff it is contained in some connected component of $T_\varepsilon(e) \cap G_2$. Thus, we observe the following property:
\begin{observation} \label{obs:placement_components_are_a_rectangular_relation}
    In the setting of \cref{def:placement_components}, the relation $\wpr$ is \emph{rectangular} (cf. \cite{DBLP:books/lib/Buchi89}) on $\wvp(u) \times \wvp(v)$. That is, any two placements of a vertex either have the same set of mutually reachable placements, or their sets of mutually reachable placements are disjoint. In other words, there are partitions $(A_i)_i$ of $\wvp(u)$ and $(B_i)_i$ of $\wvp(v)$ such that $\wpr = \bigcup_i A_i \times B_i$.
\end{observation}
In the language of placement components: For each $C_u \in \wvp(u)$, $\wpr$ contains exactly the $C_v \in \wvp(v)$ that are contained in the same placement component as $C_u$. Given another placement $C_u'$, either $C_u'$ belongs to the same placement component of $e$ and thus has the same set of mutually reachable placements, or its set of mutually reachable placements is disjoint. In the following, we will treat placement components synonymously with their corresponding tuple of placement sets $(A_i, B_i)$.

Note that the notion of placement components only makes sense with respect to a specific edge $e$; $C_u$ and $C_u'$ may belong to the same placement component for some edge but different placement components for another edge. No such property holds for the strong graph distance, which is why it would not make sense to define an analogue of placement components.

Next, we define restricted instances:
\begin{definition} \label{def:restricted_instances}
    Let $G_1$ and $G_2$ be immersed graphs  and let $\varepsilon>0$. A \emph{restricted strong graph distance instance} for $G_1$, $G_2$, $\varepsilon$ is a tuple $\mathcal{I}=(H_\mathcal{I}, \mathcal{S}_\mathcal{I}, \mathcal{M}_\mathcal{I})$, where
    \begin{itemize}
        \item $H_\mathcal{I} =(V_\mathcal{I}, E_\mathcal{I})$ is a subgraph of $G_1$,
        \item the \emph{placement system} $\mathcal{S}_\mathcal{I}$ is a family consisting of a set of placements $S_\mathcal{I}(v) \subseteq \svp(v)$ for each $v \in V_\mathcal{I}$,
        \item the \emph{reachability system} $\mathcal{M}_\mathcal{I}$ is a family in which each edge $e=\{u,v\} \in E_\mathcal{I}$ is assigned its mutual reachability relation  $M_e^\mathcal{I} = \spr \cap (S_\mathcal{I}(u) \times S_\mathcal{I}(v))$.
    \end{itemize}
    We define a \emph{restricted weak graph distance instance} as a tuple $\mathcal{I}=(H_\mathcal{I}, \mathcal{S}_\mathcal{I}, \mathcal{M_\mathcal{I}})$ such that the $S_\mathcal{I}(v) \subseteq \wvp(v)$, and $M_e^\mathcal{I}=M_e^w \cap (S_\mathcal{I}(u) \times S_\mathcal{I}(v))$.
    
    A restricted strong/weak graph distance instance is \emph{edge-consistent} if for each $C_u \in S_\mathcal{I}(u)$ and each edge $\{u,v\}$ incident at $u$, there exists some $C_v \in S_\mathcal{I}(v)$ with $(C_u, C_v) \in M_e^\mathcal{I}$.
    
    A restricted instance is \emph{nontrivial} if $H_\mathcal{I}$ is nonempty and for all $v \in V_\mathcal{I}$, $S_\mathcal{I}(v) \neq \emptyset$.

    Lastly, for two restricted instances $\mathcal{I}_1$ and $\mathcal{I}_2$, we say that $\mathcal{I}_2$ is a \emph{refinement} of $\mathcal{I}_1$ if $H_{\mathcal{I}_2} \subseteq H_{\mathcal{I}_1}$ and for each $v \in V_{\mathcal{I}_2}$, $S_{\mathcal{I}_2}(v) \subseteq S_{\mathcal{I}_1}(v)$.
\end{definition}
When we mention $\svp(v)$ resp. $\wvp(v)$, we refer to the sets of placements that were valid after running steps 1-3 of \cref{alg:gda} on the initial instance. The notion of an edge-consistent restricted instance encodes that we want to consider only placements that would still be considered (weakly) valid in the restricted reachability system. In particular, if we restrict an instance by disallowing some set of placements, we need to make sure to prune all placements whose validity depended on the disallowed placements as well. We will typically assume that restricted instances are edge-consistent, since our preprocessing produces only such instances.

When we talk about restricted instances, for clarity and convenience of notation, we will refer to $S_\mathcal{I}(v)$ when we mention (valid) placements of $v$, and to $M_e^\mathcal{I}$ when we mention mutual reachability of placements. Since $\mathcal{M}_\mathcal{I}$ is just the appropriate restriction of the reachability information for the input instance according to $\mathcal{H}_\mathcal{I}$ and $\mathcal{S}_\mathcal{I}$, we will often omit explicitly constructing it when constructing a restricted instance.

Note that \cref{obs:placement_components_are_a_rectangular_relation} holds for restricted weak graph distance instances as well. Thus, it makes sense to define placement components for restricted weak graph distance instances:
\begin{definition} \label{def:placement_components_restricted_wgd_instances}
    Let $\mathcal{I}=(H_\mathcal{I}, \mathcal{S}_\mathcal{I}, \mathcal{M}_\mathcal{I})$ be a restricted weak graph distance instance. We define $\mathcal{Z_I}$ as the \emph{component system} of $\mathcal{I}$, in which each edge $e=\{u,v\} \in E_\mathcal{I}$ is assigned the set of placement components $\mathcal{Z}_\mathcal{I}(e)$ under $\mathcal{I}$.
\end{definition}
In fact, algorithmically, we will assume that the reachability information for restricted weak graph distance instances is stored in the form of placement components, since this representation only needs $O(m_2)$ space per edge of $\mathcal{H}_\mathcal{I}$ (instead of quadratic space, cf. also the analysis of \cref{alg:gda} in \cite{AKITAYA2021101743}). By construction, for each placement component $Z_e^\mathcal{I}$ of some edge $e=\{u,v\}$ under $\mathcal{I}$ with placement sets $(A_\mathcal{I}, B_\mathcal{I})$, there exists a placement component $Z_e$ of $e$ with placement sets $(A, B)$ such that $A_\mathcal{I} = A \cap S_\mathcal{I}(u)$ and $B_\mathcal{I}= B \cap S_\mathcal{I}(v)$.

As described above, we consider restrictions that do not change the feasibility of the instance, since we disregard vertices only if they can be placed after their neighbors regardless of the neighbors' placements, and we disregard placements only if they cannot be part of a consistent graph mapping anyway. Thus, the conditions of nontriviality function in opposite 
directions: When $H_\mathcal{I}$ is empty, the instance can be considered trivially feasible, but if some $\mathcal{S}_\mathcal{I}(v) = \emptyset$, the instance is trivially infeasible.

We note that our terminology allows for the (unrestricted) input instance as an important special case:
\begin{definition}
    Let $G_1$, $G_2$ be immersed graphs and $\varepsilon >0$. The \emph{canonical strong graph distance instance} for $G_1$, $G_2$, $\varepsilon$ is the instance $\canonicalinstancesgd=(G_1, (\svp(v))_{v \in V_1}, (\spr)_{e \in E_1})$. The \emph{canonical weak graph distance instance} for $G_1$, $G_2$, $\varepsilon$ is $\canonicalinstancewgd=(G_1, (\wvp(v))_{v \in V_1}, (M_e^w)_{e \in E_1})$.
\end{definition}
Next, we formalize what it means for a restricted instance to be feasible in general:
\begin{definition} \label{def:consistent_assignments}
    Let $\mathcal{I}=(H_\mathcal{I}, \mathcal{S}_\mathcal{I}, \mathcal{M}_\mathcal{I})$ be a restricted strong (resp. weak) graph distance instance. A \emph{consistent assignment for $\mathcal{I}$} is a function that assigns each $v \in V_\mathcal{I}$ some $C_v \in \mathcal{S}_\mathcal{I}(v)$ such that for all $e=\{u,v\} \in E_\mathcal{I}$, $C_u$ and $C_v$ are mutually reachable in $\mathcal{I}$. We say that $\mathcal{I}$ is \emph{feasible} if there is a consistent assignment for $\mathcal{I}$.
\end{definition}
\begin{observation} \label{obs:graph_mappings_vs_canonical_instances}
    For given $G_1$, $G_2$, $\varepsilon$, the canonical instances $\canonicalinstancesgd$ (resp. $\canonicalinstancewgd$) have the property that each consistent assignment for $\canonicalinstancesgd$ (resp. $\canonicalinstancewgd$) implies the existence of a graph mapping $s \colon G_1 \rightarrow G_2$ that realizes $\dsgd(G_1, G_2) \leq \varepsilon$ (resp. $\dwgd(G_1, G_2) \leq \varepsilon$) and uses exactly the placements from the assignment, and vice versa.
\end{observation}
Note that the graph mapping in \cref{obs:graph_mappings_vs_canonical_instances} is not unique since we may still choose where exactly to place the vertices inside the placements. We demand a similarly strong property for restricted instances in general:
\begin{definition} \label{def:sound_restrictions}
    Let $\mathcal{I}$ be a refinement of $\canonicalinstancesgd$ (resp. $\canonicalinstancewgd$). We say that $\mathcal{I}$ is \emph{sound} if each consistent assignment for $\canonicalinstancesgd$ (resp. $\canonicalinstancewgd$) restricted to the vertices of $\mathcal{I}$ gives a consistent assignment for $\mathcal{I}$, and each consistent assignment for $\mathcal{I}$ can be extended to a consistent assignment for $\canonicalinstancesgd$ (resp. $\canonicalinstancewgd$).

    If $\mathcal{I}$ is not necessarily obtained directly by refining $\canonicalinstancesgd$ resp. $\canonicalinstancewgd$ but by refining some fixed restricted instance $\mathcal{I}_0$, we say that $\mathcal{I}$ is \emph{locally sound} if it fulfills the above property when $\canonicalinstancesgd$ is replaced by $\mathcal{I}_0$.
\end{definition}
In particular, in a (locally) sound refined instance, no placement may be disallowed that can be part of a consistent assignment of the previous instance.

The following lemma justifies our multi-step preprocessing in which we sequentially refine the remaining instance locally:
\begin{lemma}\label{lem:soundness_lemma}
    If $\mathcal{I}_0,  \mathcal{I}_1, \dots, \mathcal{I}_k$ is a sequence of restricted strong/weak graph distance instances such that for each $i \in \{1, \dots, k\}$, $\mathcal{I}_{i}$ is a locally sound refinement of $\mathcal{I}_{i-1}$, then each $\mathcal{I}_i$ is a locally sound refinement of $\mathcal{I}_0$.
\end{lemma}
\begin{proof}
    The proof is by induction: For 0-step and 1-step sequences, this follows directly from \cref{def:sound_restrictions}. If all locally sound $k-1$-step sequences fulfill the lemma, then any locally sound $k$-step sequence can be understood as a $k-1$-step sequence $\mathcal{I}_0, \dots, \mathcal{I}_{k-1}$ plus a locally sound refinement $\mathcal{I}_k$ of $\mathcal{I}_{k-1}$. By inductive hypothesis, any consistent assignment for $\mathcal{I}_0$ restricted to the vertex set of $\mathcal{I}_{k-1}$ gives a consistent assignment of $\mathcal{I}_{k-1}$. By local soundness, any consistent assignment of $\mathcal{I}_{k-1}$ restricted to the vertex set of $\mathcal{I}_k$ gives a consistent assignment of $\mathcal{I}_k$. This corresponds exactly to restricting the assignment for $\mathcal{I}_0$ to the vertex set of $\mathcal{I}_k$.

    Similarly, we can extend any consistent assignment for $\mathcal{I}_k$ to $\mathcal{I}_{k-1}$ and then extend that assignment to $\mathcal{I}_0$, which can equivalently be understood as extending the assignment for $\mathcal{I}_k$ to $\mathcal{I}_0$.
\end{proof}
Note that when we replace $\mathcal{I}_0$ by $\canonicalinstancesgd$ resp. $\canonicalinstancewgd$ in the above lemma, then we see that within any sequence of locally sound refinements beginning with the canonical instance, each refined instance is sound.

In particular, if we want to decide the soundness of a refined restricted instance, we do not necessarily need to show that it is sound by directly extending consistent assignments to the canonical instance, but may instead show that it is a locally sound refinement of some sound restricted instance.

The following observation is crucial for tractability results: Since we may treat connected components separately, we can understand complex instances as multiple independent simpler instances:
\begin{observation} \label{obs:connected_components_are_independent}
    Let $\mathcal{I}=(H_\mathcal{I}, \mathcal{S}_\mathcal{I}, \mathcal{M}_\mathcal{I})$ be a restricted strong/weak graph distance instance. If $H_\mathcal{I}$ has multiple connected components, then consistent assignments for $\mathcal{I}$ correspond one-to-one to families of consistent assignments for the connected components of $H_\mathcal{I}$. In particular, $\mathcal{I}$ is feasible iff each refinement of $\mathcal{I}$ to a connected component of $H_\mathcal{I}$ is feasible.
\end{observation}

%% file: sections/rupture-isolating_vertices.tex
\subsection{Rupture-Isolating Vertices}
\label{subsec:rupture_isolating_vertices}

In the following, we consider a novel improvement for Step~4 of \Cref{alg:gda}: Intuitively, the issue with Step~4 is that whenever a vertex on a cycle has multiple (weakly) valid placements, we do not know whether it is possible to place all edges of the cycle, starting and ending in the same placement. Cf.~Fig.~\ref{subfig:immersed_graphs_placements} for an illustration: If we start placing the cycle at any placement of $u$, we necessarily end up at the opposite placement of $u$ and hence an inconsistent placement.

Whenever we exclude specific placements from consideration, either by invalidity, by exhaustive search, or by observing that they can never be part of a consistent graph mapping (cf. \cref{subsec:blocking_placement_families}), placements of adjacent vertices may become invalid as well, and this may propagate for any number of steps. We call this process a \emph{rupture} of placements. Dealing with ruptures is computationally expensive, since a local choice may influence consistent placeability globally, necessitating an exponential number of graph explorations. Rupture-isolating vertices are vertices that 
stop ruptures from propagating from their adjacent vertices through them. To ensure that, each tuple of placements of the neighbors must be realized by a common mutually reachable placement of the rupture-isolating vertex. For the formal definition, we will build upon an instance that may already be restricted:

\begin{definition} \label{def:rupture_isolating_vertex}
    Let $\mathcal{I}=(H_\mathcal{I}, \mathcal{S}_\mathcal{I}, \mathcal{M}_\mathcal{I})$ be a nontrivial edge-consistent restricted strong/weak graph distance instance. Further, let $v \in V_\mathcal{I}$, and let $N_\mathcal{I}(v)=\{w_1, \dots, w_{k}\}$ denote the set of neighbors of $v$ in $H_\mathcal{I}$. We say that $v$ is \emph{rupture-isolating} for $\mathcal{I}$ if for each $k$-tuple $(C_1, \dots, C_k)$ of placements $C_i \in S_\mathcal{I}(w_i)$, there is some $C_v \in S_\mathcal{I}(v)$ such that for all $i$, $C_v$ and $C_i$ are mutually reachable in $\mathcal{I}$.
\end{definition}
\begin{figure}[h]
    \centering
    \includegraphics{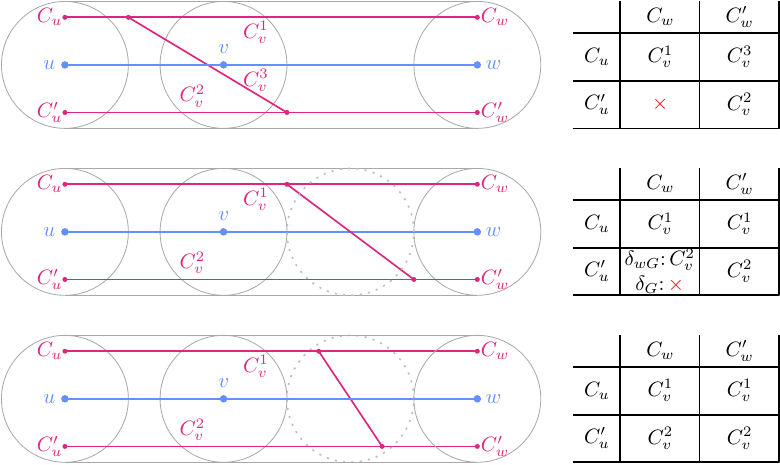}
    \caption{Examples for rupture-isolation in plane graphs $G_1$ (blue) and $G_2$ (red); Top: $v$ is not rupture-isolating; Middle: $v$ is rupture-isolating for $\dwgd$, but not for $\dsgd$; Bottom: $v$ is rupture-isolating for both $\dwgd$ and $\dsgd$}
    \label{fig:illustration_rupture_isolation}
\end{figure}
Cf.~\cref{fig:illustration_rupture_isolation} for an illustration: In the top example, $v$ is rupture-isolating for neither the strong nor the weak graph distance, since there is no placement of $v$ that allows placing $u$ onto $C_u'$ and $w$ onto $C_w$. In the middle example, there is a path between $C_v^1$ and $C_w'$, which can be traversed nonmonotonously by the weak graph distance to obtain a path from $C_w$ to $C_v^2$, but not by the strong graph distance (as indicated by the dotted $\varepsilon$-ball). In the bottom example, backtracking within the dotted $\varepsilon$-ball suffices, thus $v$ is rupture-isolating for both distances.

\cref{lem:rupture_isolation_can_be_used_for_wgd} formalizes our intuition that rupture-isolating vertices allow placing their incident subgraphs separately:
\begin{lemma}\label{lem:rupture_isolation_can_be_used_for_wgd}
    Let $\mathcal{I}=(H_\mathcal{I}, \mathcal{S}_\mathcal{I}, \mathcal{M}_\mathcal{I})$ be a nontrivial edge-consistent restricted strong (resp. weak) graph distance instance, and let $R \subseteq V_\mathcal{I}$ be a set of rupture-isolating vertices for $\mathcal{I}$. Let $V'$ denote $V_{\mathcal{I}}\backslash R$ and $H'=H_\mathcal{I}[V']$. Then, the refinement of $\mathcal{I}$ to the strong (resp. weak) graph distance instance $\mathcal{I'}$ on the graph $H'$ with placement sets $(S_\mathcal{I}(v))_{v \in V'}$ is locally sound.
\end{lemma}

\begin{proof}
    Since we do not disallow placements, it is obvious that restricting a consistent assignment for $\mathcal{I}$ always gives a consistent assignment for $\mathcal{I}'$.

    Conversely, assume we are given a consistent assignment $f$ for $\mathcal{I}'$. For any vertex in $R$ that has no neighbors in $R$, we assign it one of its placements that is mutually reachable from all the placements of its incident vertices as defined by $f$, which exists due to the definition of rupture-isolation.

    Next, we describe how to consistently place some $v \in R$ that has neighbors in $R$. If we have not yet placed any of $v$'s neighbors in $R$, we can choose any placement of $v$ that allows placing the vertices from $N_{\mathcal{I}}(v) \backslash R$ onto their placements from $f$ as before. If we have already placed some subset $S \subseteq R \cap N_{\mathcal{I}}(v)$, we can do essentially the same, choosing a placement that is mutually reachable from all placements defined by $f$ as well as the placements chosen for the vertices in $S$, which again exists due to rupture-isolation.

    Thus, by including consistent placements for the vertices of $R$, we obtain a consistent assignment for $\mathcal{I}$ that is an extension of $f$.
\end{proof}
Moreover, since we do not change the mutual reachability system of any remaining edge, the constructed instance $\mathcal{I}'$ is edge-consistent. If it is trivial, then it is so because $H'$ is empty, in which case we may immediately conclude that $\mathcal{I}$ is feasible.

Recall that by \cref{obs:connected_components_are_independent}, if $H'$ has multiple connected components, we may consider each connected component separately in subsequent steps of our decision algorithms.

\subsubsection{Identifying Rupture-Isolating Vertices}
In the following, we discuss how to identify rupture-isolating vertices. The results differ for the weak graph distance and the strong graph distance, thus we treat both measures separately. Moreover, we observe several special cases of vertices where structural observations imply that they are always rupture-isolating.

\paragraph{Weak Graph Distance}
To decide whether a vertex is rupture-isolating for a restricted weak graph distance instance, we may use the following lemma:
\begin{restatable}{lemma}{decidingri} \label{lem:deciding_rupture_isolation}
    Let $\mathcal{I}=(H_\mathcal{I}, \mathcal{S}_\mathcal{I}, \mathcal{M}_\mathcal{I})$ be a nontrivial edge-consistent restricted weak graph distance instance. We can decide for each $v \in V_\mathcal{I}$ in $O(\deg(v) \cdot m_2)$ time whether $v$ is rupture-isolating.
\end{restatable}
\begin{proof}
    Let $N_{\mathcal{I}}(v) = \{w_1, \dots, w_{\deg(v)}\}$, and let $e_i = \{v, w_i\}$ for $i = 1, \dots, \deg(v)$. Intuitively, it seems like we might need to iterate over all tuples of placements of the $w_i$, of which there could be up to $O(m_2^{\deg(v)})$ many. However, we know by Obs. \ref{obs:placement_components_are_a_rectangular_relation} that a placement of $v$ and a placement of $w_i$ are mutually reachable iff they lie within the same placement component $Z_{e_i}$. Thus, we may consider all placements of $w_i$ within the same placement component simultaneously. While this does not decrease the number of possible placements asymptotically, it helps to severely limit the number of tuples we have to consider: Also by Obs. \ref{obs:placement_components_are_a_rectangular_relation}, each placement $C_v$ of $v$ belongs to exactly one placement component $Z_{e_i}$ for each $e_i$.  Hence, the Cartesian product of the projections, i.e. the function defined via $\textit{pct}(C_v) = (Z_{e_1}, \dots, Z_{e_{\textit{deg}(v)}})$ is well-defined as well. Thus, if $\prod_{i \in \{1, \dots, \deg(v)\}} |\mathcal{Z}_\mathcal{I}(e_i)| > |S_{\mathcal{I}}(v)|$, we can immediately conclude that $v$ is not rupture-isolating.
    Since the number of placements of $v$ is bounded by $m_2$, so is the number of tuples of placement components we may have to consider otherwise. Then, we can suitably enumerate these tuples in a boolean array and iterate over the $C_v$, marking a tuple in the array as ``true'' as soon as we find a $C_v$ that realizes exactly that tuple.
    The running time is dominated by the loop, which loops over all $|S_{\mathcal{I}}(v)| = O(m_2)$ placements of $v$ and has to look up the corresponding placement component for each of the $\deg(v)$ neighbors of $v$, thus taking $O(\deg(v) \cdot |S_{\mathcal{I}}(v)|)=O(\deg(v) \cdot m_2)$ time in total.
\end{proof}
\Cref{alg:decision_algorithm_rupture_isolation} implements Lemma \ref{lem:deciding_rupture_isolation}, assuming that 
each vertex placement stores pointers to its placement component for each incident edge, which can be done for all vertices in $O(m_1m_2)$ total preprocessing time.

\begin{algorithm}[h]
    \caption{Deciding whether $v \in V_\mathcal{I}$ is rupture-isolating} \label{alg:decision_algorithm_rupture_isolation}
    \begin{algorithmic}[1]
        \State \textbf{if} $\prod_{w \in N_{\mathcal{I}}(v)} |\mathcal{Z}_\mathcal{I}(\{v, w\})| > |{S}_\mathcal{I}(v)|$ \textbf{then return false}.
        \State $B \gets \deg(v)$-dimensional Boolean array of shape $|\mathcal{Z}_\mathcal{I}(\{v, w_1\})| \times \dots \times |\mathcal{Z}_\mathcal{I}(\{v, w_{\deg(v)}\})|$. \Comment{For this, suitably enumerate the $\mathcal{Z}_\mathcal{I}(\{v, w_i\})$; Initially, set each entry to \textbf{false}.}
        \State \textbf{for each} $C_v \in {S}_\mathcal{I}(v)$:
        \State \quad $\textit{pct}(C_v) \gets$ tuple of the indices of the $\mathcal{Z}_\mathcal{I}(\{v, w_i\})$ containing $C_v$.
        \State \quad $B[\textit{pct}(C_v)] \gets \textbf{true}$.
        \State \textbf{if} any entry in $B$ is \textbf{false then return false}.
        \State \textbf{return true.}
    \end{algorithmic}
\end{algorithm}
\noindent This decision algorithm can also be used to compute all rupture-isolating vertices of $H_\mathcal{I}$:
\begin{corollary} \label{cor:computing_rupture_isolation}
    Let $\mathcal{I}=(H_\mathcal{I}, \mathcal{S}_\mathcal{I}, \mathcal{M}_\mathcal{I})$ be a nontrivial edge-consistent restricted weak graph distance instance. The set of all rupture-isolating vertices in $H_\mathcal{I}$ can be computed in $O(m_1m_2)$ time.
\end{corollary}
\begin{proof}
    We repeat the decision algorithm from \cref{lem:deciding_rupture_isolation} for each $v \in V_\mathcal{I}$. The running time is $
        O\left(\sum_{v \in V_\mathcal{I}} \deg(v) \cdot m_2\right) = O\left(m_2 \cdot \sum_{v \in V_\mathcal{I}} \deg(v)\right) = O(m_1m_2).$
\end{proof}
Since steps 1-3 of the general decision algorithm \ref{alg:gda} already take $O(m_1m_2)$ time, the algorithm from \cref{cor:computing_rupture_isolation} can be added without additional asymptotic cost.

\begin{figure}[h]
    \centering
    \includegraphics{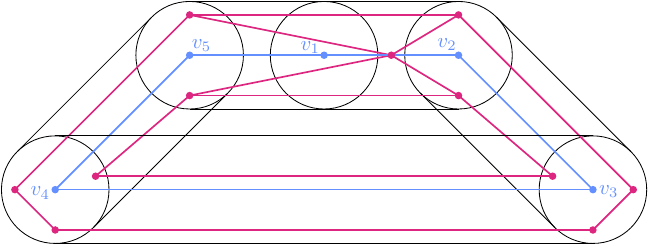}
    \caption{Plane graphs $G_1$ (blue) and $G_2$ (red) where initially, only $v_1$ and $v_2$ are rupture-isolating, but after disregarding them, $v_3$ and $v_5$, and in another step: $v_4$, become rupture-isolating as well (for both the strong and weak graph distance)}
    \label{fig:rupture_isolation_propagation}
\end{figure}

While this finds all rupture-isolating vertices in $H_\mathcal{I}$, rupture-isolation may also propagate, e.g., a previously non-rupture-isolating vertex may become rupture-isolating when some of its neighbors can be disregarded due to rupture-isolation. Cf. \cref{fig:rupture_isolation_propagation} for an example. Thus, we want to apply \cref{cor:computing_rupture_isolation} in rounds, iteratively removing sets of (newly) rupture-isolating vertices until none remain. By \cref{lem:soundness_lemma,lem:rupture_isolation_can_be_used_for_wgd}, the result of this sequence is a (locally) sound refinement.

\begin{lemma} \label{lem:truncation_algo_wgd}
    Let $\mathcal{I}=(H_\mathcal{I}, \mathcal{S}_\mathcal{I}, \mathcal{M}_\mathcal{I})$ be a nontrivial edge-consistent restricted weak graph distance instance. We can \emph{truncate} $H_\mathcal{I}$ to produce a locally sound edge-consistent refinement $\mathcal{I}_\textnormal{trunc}$ of $\mathcal{I}$ that retains only non-rupture-isolating vertices in $O(n_1m_1m_2)$ time.
\end{lemma}
\begin{proof}
    We apply \cref{cor:computing_rupture_isolation} in rounds, disregarding the rupture-isolating vertices found in each round until the set of non-rupture-isolating vertices $V_r$ stabilizes for one round. Since we never insert (but only remove) vertices into $V_r$, this happens after at most $n_1$ rounds and thus $O(n_1m_1m_2)$ total time due to \cref{cor:computing_rupture_isolation}. Local soundness follows from \cref{lem:soundness_lemma,lem:rupture_isolation_can_be_used_for_wgd}. Since we do not modify the placement system of the remaining vertices nor the mutual reachability system of the remaining edges, edge-consistency is preserved.
\end{proof}
While we could modify this algorithm to output sequences of rupture-isolating vertex sets~$R_i$ or refinements $\mathcal{I}_i$ within the same time bound, the existence of such a chain suffices due to \cref{lem:soundness_lemma}. The idea of \cref{lem:truncation_algo_wgd} is implemented in \cref{alg:truncation_algorithm_wgd}. Note that it may happen that $\mathcal{I}_\textnormal{trunc}$ is trivial because no non-rupture-isolating vertices remain, in which case we may immediately conclude that $\mathcal{I}$ is feasible (and thus, if $\mathcal{I}$ is sound, that $\dwgd(G_1, G_2) \leq \varepsilon$).

Also note that $\mathcal{I}_\textnormal{trunc}$ would be well-defined even if the truncation order was not, because any vertex that is rupture-isolating for $\mathcal{I}$ stays rupture-isolating for any vertex-restricted refinement of $\mathcal{I}$ (as long as we do not restrict the placements).

\begin{algorithm}[h]
    \caption{Truncation algorithm for rupture-isolating vertices in $\mathcal{I}=(H_\mathcal{I}, \mathcal{S}_\mathcal{I}, \mathcal{M}_\mathcal{I})$} \label{alg:truncation_algorithm_wgd}
    \begin{algorithmic}[1]
        \State \textbf{if} $\mathcal{I}$ is trivial or not edge-consistent \textbf{then return} ``trivial or inconsistent instance''.
        \State $V_r \gets V_\mathcal{I}$
        \State \textbf{do}
        \State \quad $R' \gets \{v \in V_r \mid v \text{ is rupture-isolating in } H_\mathcal{I}[V_r] \text{ (w.r.t. $\mathcal{S}_\mathcal{I}$ and $\mathcal{M}_\mathcal{I}$ restricted to $V_r$)}\}$.
        \State \quad $V_r \gets V_r\backslash R'$. \Comment{Iteratively remove rupture-isolating vertices}
        \State \textbf{while $R' \neq  \emptyset$} \Comment{Repeat until $V_r$ stabilizes (no rupture-isolating vertices remain)}
        \State \Return $\mathcal{I}_\textnormal{trunc}$ induced by $H_\mathcal{I}[V_r], ({S}_\mathcal{I}(v))_{v \in V_r}$. \Comment{Return the \emph{truncated instance}}
    \end{algorithmic}
\end{algorithm}

\paragraph{Strong Graph Distance}
For the strong graph distance, we cannot make use of placement components since reachability relations may now be arbitrary binary relations. In the following, we present an FPT algorithm to decide whether a vertex is rupture-isolating, parameterized in its number of placements, and moreover show that without parameterization, rupture-isolation is coNP-complete to decide for the strong graph distance. The algorithm makes use of the following notion, which classifies the placements of neighbors of a fixed vertex based on their mutual reachability:
\begin{definition}
    Let $\mathcal{I}=(H_\mathcal{I}, \mathcal{S}_\mathcal{I}, \mathcal{M}_\mathcal{I})$ be a restricted strong graph distance instance, and let $v \in V_\mathcal{I}$. Also assume that we are given a fixed numbering $C_1, \dots, C_{\ell_v}$ of the placements in $S_\mathcal{I}(v)$. Lastly, let $w$ be a neighbor of $v$. For each placement $C_w \in S_\mathcal{I}(w)$ of $w$, we define its \emph{signature} as a binary $\ell_v$-tuple $\textit{sg}(C_w) \in \{0,1\}^{\ell_v}$ in which the $i${th} entry is $1$ iff $C_i$  and $C_w$ are mutually reachable in $\mathcal{M}_\mathcal{I}$.
    Further, let $\textit{SG}(w) = \{sg(C_w) \mid C_w \in S_\mathcal{I}(w)\}$ denote the \emph{signature set} of $w$.
\end{definition}
For clarity, we additionally define the following shorthand notation to compute the bitwise AND of each pair of elements in two sets of boolean $k$-tuples:
\begin{definition}
    Let $A$ and $B$ be sets of boolean $k$-tuples. We define
    \begin{equation*}
        A \odot B := \{(a_1 \cdot b_1, \dots, a_k \cdot b_k) \mid (a_1, \dots, a_k) \in A, (b_1, \dots, b_k) \in B\},
    \end{equation*}
    that is, we compute the bitwise AND of each pair of elements. For sets $A_1, \dots, A_n$, we define
    \begin{equation*}
        \bigodot_{i=1}^n A_i = A_1 \odot A_2 \odot \dots \odot A_n.
    \end{equation*}
\end{definition}
The key observation for our algorithm is as follows:
\begin{lemma} \label{lem:rupture_isolation_placement_signatures}
    Let $\mathcal{I}=(H_\mathcal{I}, \mathcal{S}_\mathcal{I}, \mathcal{M}_\mathcal{I})$ be a nontrivial edge-consistent restricted strong graph distance instance, and let $v \in V_\mathcal{I}$. Assume that the placements in $S_{\mathcal{I}}(v)$ are numbered arbitrarily. Further, let $N_{\mathcal{I}}(v) = \{w_1, \dots, w_{\deg(v)}\}$ denote the set of neighbors of $v$.

    Then, $v$ is rupture-isolating if and only if $\mathbf{0} = (0, \dots, 0) \notin \bigodot_{i=1}^{\deg(v)} \textit{SG}(w_i)$.
\end{lemma}
\begin{proof}
    Each vector $a \in \bigodot_{i=1}^{\deg(v)} \textit{SG}(w_i)$ is the bitwise AND of some tuple of vectors from the $\textit{SG}(w_i)$. In particular, each bit of $a$ is $0$ iff at least one of the corresponding bits of these vectors is $0$. Since each such vector $\textit{sg}(C_{w_i})$ encodes the placements of $v$ that are reachable from $C_{w_i}$, $a$ has a $1$-entry in position $j$ iff $C_j$ is mutually reachable from all placements from the  tuple of placements of the $w_i$ that gave rise to $a$. Thus, any vector in $\bigodot_{i=1}^{\deg(v)} \textit{SG}(w_i)$ encodes all consistent placement choices for some tuple of placements of the neighbors. If $\mathbf{0} \in \bigodot_{i=1}^{\deg(v)} \textit{SG}(w_i)$, that means that some tuple of placements of the neighbors has no consistent placement of $v$, which is the case iff $v$ is not rupture-isolating.
\end{proof}
The FPT algorithm works as follows: Using dynamic programming, compute $\bigodot_{i=1}^{\deg(v)} \textit{SG}(w_i)$ by incrementally computing the bitwise AND with the signature sets of the neighbors. By doing so, we can check whether $v$ is non-rupture-isolating according to \cref{lem:rupture_isolation_placement_signatures} while always considering sets of size at most $2^{\ell_v}$.
\begin{lemma} \label{lem:deciding_rupture_isolation_sgd}
    Let $\mathcal{I}=(H_\mathcal{I}, \mathcal{S}_\mathcal{I}, \mathcal{M}_\mathcal{I})$ be a nontrivial edge-consistent restricted strong graph distance instance. We can decide for each $v \in V_\mathcal{I}$ in $O(\deg(v) \cdot \ell_v \cdot \ell \cdot  2^{\ell_v})$ time whether $v$ is rupture-isolating, where $\ell = \max_{v' \in V_\mathcal{I}} |S_\mathcal{I}(v')|$ is the maximum number of placements of a vertex in $\mathcal{I}$, and $\ell_v=|S_\mathcal{I}(v)|$ is the number of placements of $v$.
\end{lemma}
\begin{proof}
    The algorithm is a fairly simple dynamic program: First, we set $S \gets \textit{SG}(w_1)$. Then, we incrementally compute $S \gets S \odot \textit{SG}(w_i)$ by computing the bitwise AND of each pair of vectors in $S$ and $\textit{SG}(w_i)$. If at any point $\mathbf{0} \in S$, we immediately output false. Otherwise, we output true after the final iteration.
    
    Correctness follows from \cref{lem:rupture_isolation_placement_signatures}. For the running time, first observe that there are at most $O(\deg(v))$ many iterations, one for each neighbor. In each iteration, we first need to compute $\textit{SG}(w_i)$. This can be done in $O(\ell \cdot \ell_v)$ time. $\textit{SG}(w_i)$ has at most $\ell$ distinct entries.

    Afterwards, we need to compute $S \odot \textit{SG}(w_i)$. Since $S$ contains boolean $\ell_v$-tuples, there are at most $2^{\ell_v}$ distinct entries in any interim state of $S$. For each pair of tuples, the bitwise AND can be computed in $O(\ell_v)$ time, and thus, $S \odot \textit{SG}(w_i)$ can be computed in $O(\ell_v \cdot \ell \cdot 2^{\ell_v})$ time.
\end{proof}
Similar to \cref{alg:truncation_algorithm_wgd} and \cref{lem:truncation_algo_wgd}, we may obtain a truncation algorithm for the strong graph distance by using \cref{lem:deciding_rupture_isolation_sgd} to decide whether each vertex is rupture-isolating. The running time is $O(n_1m_1\ell^2 \cdot 2^\ell)$, where $\ell=\max_{v' \in V_{\mathcal{I}}} |S_\mathcal{I}(v')|$ is the maximum number of placements of a vertex in $\mathcal{I}$.

The following lemma justifies why we do not expect a polynomial-time algorithm for finding rupture-isolating vertices for the strong graph distance. For simplicity, we phrase the lemma and its proof with regard to the geometric graphs; in the terminology of \cref{def:rupture_isolating_vertex}, the problem that will be hard is to decide whether $v$ is rupture-isolating for $\canonicalinstancesgd$.
\begin{lemma} \label{lem:conp-hardness-rupture-isolation-sgd}
    Deciding whether a vertex $v$ in $G_1$ is rupture-isolating for the strong graph distance is coNP-complete even if $G_1$ is a plane star, $G_2$ is bipartite and all vertices of $G_1$ except for $v$ have exactly two placements.
\end{lemma}
\begin{proof}
    Membership in coNP is easy to see: When we fix some method to number the placements of each neighbor of $v$, a certificate for non-rupture-isolation is a list of placement numbers corresponding to a tuple of placements for the neighbors of $v$ that cannot be realized by any one placement of $v$. This certificate obviously has polynomial length. To validate a certificate, we need to perform steps 1-3 of \cref{alg:gda} on $G_1$, $G_2$, and then iterate over the placements of $v$ and determine whether there is indeed no placement that realizes the specific leaf placements from the certificate, which can be done in polynomial time due to \cite{AKITAYA2021101743}.

    To see coNP-hardness, we reduce from the complement of the boolean satisfiability problem for CNF formulas. Thus, let $\varphi$ be a CNF formula. The idea is that the leaves of the star $G_1$ correspond to the variables of $\varphi$. In $G_2$, each of the leaves of $G_1$ has two placement options, one encoding assigning the variable the value ``true'' and the other encoding the value ``false''. For the center of the star $G_1$, we have one placement option per clause of the formula $\varphi$, and we construct the edges of $G_2$ such that placing the center onto a clause is possible iff the leaves are placed onto an unsatisfying assignment for that clause. Since tuples of leaf placements correspond one-to-one to variable assignments, the center is rupture-isolating iff for each variable assignment, there is an unsatisfied clause, which is the case iff $\varphi$ is unsatisfiable.

    To make this more precise, let $x_1, \dots, x_n$ denote the variables of $\varphi$, and let $C_1, \dots, C_m$ denote the clauses of $\varphi$. We may assume that each variable occurs as a positive literal at least once and as a negative literal at least once. Otherwise, we can simplify $\varphi$ by assigning the values of such variables greedily to satisfy the corresponding clauses, removing them from consideration. Moreover, we may omit tautological clauses, i.e., clauses that contain a variable and its negation.

    We set $\varepsilon = 1$. The abstract graph $G_1$ has vertices $v$ and $v_1, \dots v_n$ and edges $\{v, v_i\}$ for $i \in \{1, \dots, n\}$. For the embedding of $G_1$, we place $v$ at the origin and place the $v_i$ such that none of the $\varepsilon$-balls overlap each other nor an $\varepsilon$-tube around a non-incident edge, and such that $v$ and the $v_i$ are more than $4\varepsilon$ 
    apart. For example, this can be achieved by placing the $v_i$ (roughly) onto a sufficiently large circle or regular $m$-gon. 
    As always, we avoid having overlapping edges, and thus the resulting star with center $v$ and leaves $v_1 \dots, v_n$ is plane.

    For the construction of $G_2$, we first place two vertices $w_i^0$ and $w_i^1$ at distance $\leq 1$ around each $v_i$. Then, we construct a gadget for each clause $C_j = L_j^1 \vee \dots \vee L_j^k$ as follows: First, we add a vertex $u_j$ within $B_1(v)$. For each variable $x_i$ that occurs as a positive literal ($L=x_i$) in $C_j$, we add an edge $\{u_j, w_i^0\}$ to $G_2$. For each variable $x_i$ that occurs as a negative literal ($L=\neg x_i$) in $C_j$, we add an edge $\{u_j, w_i^1\}$ instead. For all variables $x_i$ that do not occur in $C_j$, we add two edges $\{u_j, w_i^0\}$, $\{u_j, w_i^1\}$. Cf. \cref{fig:illustration_reduction_ri_sgd} for an illustration of the reduction. 
    
    \begin{figure}
        \centering
        \includegraphics{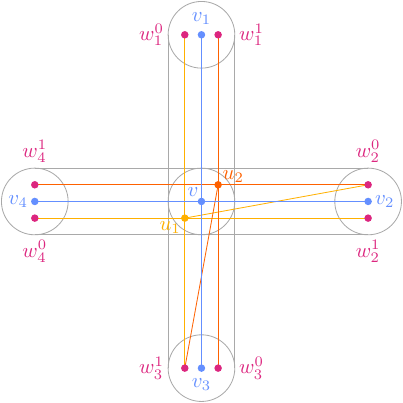}
        \caption{The reduction of \cref{lem:conp-hardness-rupture-isolation-sgd} on $\varphi=(x_1 \vee \neg x_3 \vee x_4) \wedge (\neg x_1 \vee x_2 \vee \neg x_4) \wedge \dots$ (for visual clarity, we consider only two clauses). $G_1$ is depicted in blue; $G_2$ consists of variable assignment gadgets (red) and clause gadgets for the first (yellow, containing $u_1$) and second (orange, containing $u_2$) clause. Since the depicted part of $\varphi$ is satisfiable, $v$ is not rupture-isolating. Any satisfying assignment, (e.g. the one in which every variable is assigned the truth value 1), corresponds to a tuple of placements of the $w_i^b$ (in the example, $(w_i^1)_i$) that is not realized by a placement of $v$. Conversely, any unsatisfying assignment, (e.g. the one that assigns each variable the truth value 0 except for $x_3$), is realized by at least one placement (in the example, the one containing $u_1$) of $v$.}
        \label{fig:illustration_reduction_ri_sgd}
    \end{figure}

    By construction, each $v_i$ has exactly two placements, one that contains $w_i^0$ and one that contains $w_i^1$. Moreover, $v$ has exactly $m$ placements, each containing exactly one of the $u_j$. By construction of the embedding, all $\varepsilon$-balls and tubes are separated and since the distance between $v$ and $v_i$ is more than $4\varepsilon$, no edge $\{v, v_i\}$ contains a point from which both the $\varepsilon$-ball around $v$ and the $\varepsilon$-ball around $v_i$ can be reached within distance $\varepsilon$. Thus, the only options to place $\{v, v_i\}$ within Fréchet distance $\leq 1$ are by mapping $v$ onto a placement containing some $u_j$ and the edge through some edge $\{u_j, w_i^b\}$. In particular, that edge has to exist. By construction, an edge $\{u_j, w_i^b\}$ exists iff assigning $x_i$ the value $b \in \{0,1\}$ does not immediately 
    satisfy $C_j$, i.e., either $x_i$ does not occur in $C_j$, or we would need to assign $x_i$ the value $1-b$ to satisfy $C_j$. Thus, there is a graph mapping in which all the $v_i$ are mapped onto some tuple of their placements and $v$ is mapped onto $u_j$ if and only if the corresponding variable assignment does not satisfy the clause $C_j$. In particular, a tuple of placements for the $v_i$ admits a consistent placement of $v$ if and only if the corresponding variable assignment is not satisfying for $\varphi$.

    If the vertex $v$ is rupture-isolating, then every tuple of placements of the leaves admits a consistent placement of $v$. By the above characterization, this means that every variable assignment leaves at least one clause unfulfilled, which means that $\varphi$ is unsatisfiable.

    Conversely, if $\varphi$ is unsatisfiable, then every variable assignment leaves at least one clause unfulfilled. Since each variable assignment corresponds one-to-one to a tuple of placements of the $v_i$, each such tuple has a consistent placement of $v$ (i.e., the one corresponding to the unfulfilled clause). By definition, this means that $v$ is rupture-isolating.

    Thus, we see that $v$ is rupture-isolating if and only if $\varphi$ is unsatisfiable, and hence 
    deciding rupture-isolation for the strong graph distance is coNP-complete in general.
\end{proof}

\paragraph{Special Cases of Rupture-Isolating Vertices}
Here, we consider several cases of vertices where structural observations imply that they are always rupture-isolating. \cref{obs:trivial_conditions_ri} and \cref{cor:rupture_isolation_tree} apply for the strong and weak graph distance, whereas \cref{lem:placement_components_rupture_isolation2} applies only for the weak graph distance. These results are of particular interest to bound the  occurrence of non-rupture-isolating vertices for realistic networks. Furthermore, for restricted strong graph distance instances, \cref{obs:trivial_conditions_ri} and \cref{cor:rupture_isolation_tree} can be used to truncate at least a subset of rupture-isolating vertices in polynomial time (note that \cref{lem:rupture_isolation_can_be_used_for_wgd} applies to any subset of the rupture-isolating vertices, so truncating just a subset still results in a locally sound refinement).

\begin{observation} \label{obs:trivial_conditions_ri}
    Let $\mathcal{I}=(H_\mathcal{I}, \mathcal{S}_\mathcal{I}, \mathcal{M}_\mathcal{I})$ be a nontrivial edge-consistent restricted strong resp.\ weak graph distance instance.
    \begin{enumerate}
        \item If $v \in V_\mathcal{I}$ has at most one neighbor in ${H}_\mathcal{I}$, then $v$ is rupture-isolating for $\mathcal{I}$.
        \item If $v \in V_\mathcal{I}$ has exactly one placement in $S_\mathcal{I}(v)$, then $v$ is rupture-isolating for $\mathcal{I}$.
    \end{enumerate}
\end{observation}
\begin{proof}
    \begin{enumerate}
        \item If $v$ has no neighbors, then \cref{def:rupture_isolating_vertex} holds trivially. If $v$ has exactly one neighbor $w$, \cref{def:rupture_isolating_vertex} demands that for every placement $C_w$ of $w$, there exists a mutually reachable placement of $v$. This immediately follows from edge-consistency. 
        \item If $v$ has exactly one placement $C_v$, then $C_v$ and every placement $C_i$ of a neighbor $w_i$ of $v$ have to be mutually reachable due to edge-consistency. Thus, any tuple $(C_1, \dots, C_{\deg(v)})$ of placements of the $w_i$ is realized (in the sense of \cref{def:rupture_isolating_vertex}) by $C_v$. \qedhere
    \end{enumerate}
\end{proof}
We observe that all vertices of tree-substructures (trees rooted in the remaining graph in at most one vertex) except for the roots are transitively rupture-isolating:
\begin{corollary} \label{cor:rupture_isolation_tree}
    Let $\mathcal{I}=(H_\mathcal{I}, \mathcal{S}_\mathcal{I}, \mathcal{M}_\mathcal{I})$ be a nontrivial edge-consistent restricted strong/weak graph distance instance. If $v \in V_\mathcal{I}$ is a non-root vertex of a tree-substructure of $H_\mathcal{I}$, then there exists a chain of (locally sound) refinements that modify $\mathcal{I}$ by removing rupture-isolating vertices such that $v$ gets removed in some refinement during that chain.
\end{corollary}
\begin{proof}
Leaf vertices of tree-substructures are rupture-isolating due to the first statement of \cref{obs:trivial_conditions_ri}. After their truncation, their parents are leaves and thus rupture-isolating in the remaining graph, and this propagates up to the root (the vertex in which the tree-substructure is connected to the remaining graph). If a tree-substructure forms a connected component, i.e., has no root vertex connected to the remaining graph, then all its vertices are transitively rupture-isolating.
\end{proof}
In particular, if we run \cref{alg:truncation_algorithm_wgd} on $\mathcal{I}$, no tree-substructures will remain in $\mathcal{I}_\textnormal{trunc}$. As mentioned above, for the strong graph distance, we can just omit the tree-substructures without executing a full exponential-time truncation, still obtaining a locally sound refinement.

\begin{lemma} \label{lem:placement_components_rupture_isolation2}
    Let $\mathcal{I}=(H_\mathcal{I}, \mathcal{S}_\mathcal{I}, \mathcal{M}_\mathcal{I})$ be a nontrivial edge-consistent restricted weak graph distance instance and let $v \in V_\mathcal{I}$ have at least one placement in $\mathcal{I}$. If there is at most one $w \in N_{\mathcal{I}}(v)$ s.t. $|\mathcal{Z}_\mathcal{I}(\{v,w\})| \geq 2$, $v$ is rupture-isolating.
\end{lemma}
\begin{proof}
    First, consider the case where there is no $w \in N_{\mathcal{I}}(v)$ with $|\mathcal{Z}_\mathcal{I}(\{v,w\})| \geq 2$. Let $(C_1, \dots, C_k)$ be a given tuple of placements for the neighbors $w_1, \dots, w_k$ of $v$. By nontriviality, $v$ has some placement $C_v$. Consider some fixed $w_i$. By edge-consistency, $C_v$ is connected to some placement $C$ of $w_i$, and since $\{v, w_i\}$ only has one placement component by assumption, $C$ and $C_i$ lie within the same placement component. Thus, $C_i$ and $C_v$ are mutually reachable. Since this holds independent of the choice of $w_i$, $v$ is rupture-isolating.

    Next, consider the case where there is exactly one $w \in N_{\mathcal{I}}(v)$ with $|\mathcal{Z}_\mathcal{I}(\{v,w\})| \geq 2$. Without restriction, let $w_1, \dots, w_k$ be $v$'s neighbors and let $w_1$ be the one that has multiple placement components. Again, consider a given tuple  $(C_1, \dots, C_k)$ of placements of the $w_i$ under $\mathcal{I}$. By edge-consistency, there exists some placement $C_v$ of $v$ such that $C_1$ and $C_v$ are mutually reachable. Using that placement $C_v$, we can continue with the argument for $w_2, \dots, w_k$ as in the previous case.
\end{proof}
Intuitively, if there is no incident edge that has multiple placement components, then every placement of $v$ will be compatible with every tuple of placements of the adjacent vertices. If there is exactly one incident edge that has multiple placement components, then the chosen placement of the corresponding neighboring vertex may limit our choices for the placement of $v$, but crucially, the remaining placement(s) are still guaranteed to be compatible with the placements of the remaining neighbors, since these edges only contained a single placement component to begin with.

Note that \cref{obs:trivial_conditions_ri}, \cref{lem:placement_components_rupture_isolation2} and \cref{cor:rupture_isolation_tree} apply throughout the execution of \cref{alg:truncation_algorithm_wgd} as well. For example, any vertex that retains at most one neighbor will become rupture-isolating for the remaining graph and thus be removed in the next iteration, and if any subgraph becomes a tree-substructure for the remaining graph after some iteration, it will be truncated in the subsequent iteration(s). The proof of \cref{cor:rupture_isolation_tree} also implies that all non-root vertices of a rooted tree-substructure of height $h$ are truncated after at most $h$ iterations. An unrooted tree-substructure is fully truncated after at most $\lceil \frac{\text{diam}}{2} \rceil + 1$ iterations, where $\text{diam}$ is the diameter of the tree-substructure.

\subsubsection{Rupture-Isolating Edges}
\label{subsubsec:rupture_isolating_edges}
So far, we considered the concept of a rupture-isolating vertex, which is a vertex $v$ that can always be considered last because we can guarantee that for any tuple of placements that we may choose for $v$'s neighbors, $v$ has a placement that is consistent with the placements from that tuple.
Naturally, the question arises of whether it makes sense to define a similar notion of rupture-isolation for the edges of a (restricted) strong or weak graph distance instance. In fact, there is a natural extension that also leads to a very simple characterization as well as an efficient truncation procedure: Consider some edge $\{u,v\}$ of a restricted instance. If we try to apply the idea of rupture-isolation for vertices, that would mean that for any pair of placements of $u$ and $v$, there is a consistent placement of $\{u,v\}$, i.e., that any pair of placements is mutually reachable. Formally:
\begin{definition}
    Let $\mathcal{I}=(H_\mathcal{I}, \mathcal{S}_\mathcal{I}, \mathcal{M}_\mathcal{I})$ be a nontrivial edge-consistent restricted strong/weak graph distance instance. An edge $\{u,v\} \in E_\mathcal{I}$ is \emph{rupture-isolating} for $\mathcal{I}$ if $M_e^\mathcal{I}$ is the entire cartesian product $S_\mathcal{I}(u) \times S_\mathcal{I}(v)$.
\end{definition}
For restricted weak graph distance instances, this is equivalent to $|\mathcal{Z}_\mathcal{I}(e)|=1$, i.e., edges are rupture-isolating iff they have a single placement component.

As with rupture-isolating vertices, disregarding rupture-isolating edges has no impact on the feasibility of a restricted instance:
\begin{lemma}
    Let $\mathcal{I}=(H_\mathcal{I}, \mathcal{S}_\mathcal{I}, \mathcal{M}_\mathcal{I})$ denote a nontrivial edge-consistent restricted strong resp. weak graph distance instance. Further, let $H'_\mathcal{I}$ denote a subgraph of $H_\mathcal{I}$ with vertex set $V'_\mathcal{I}=V_\mathcal{I}$ and edge set $E'_\mathcal{I}\subseteq E_\mathcal{I}$ such that each $e \in E_\mathcal{I}\backslash E'_\mathcal{I}$ is rupture-isolating.

    Then, the refinement of $\mathcal{I}$ to $\mathcal{I'}=(H_\mathcal{I}', \mathcal{S}_\mathcal{I}, (M_e^\mathcal{I})_{e \in E'_\mathcal{I}})$ is nontrivial, edge-consistent and locally sound.
\end{lemma}
\begin{proof}
    Any consistent assignment for $\mathcal{I}$ is obviously a consistent assignment for $\mathcal{I}'$. Conversely, a consistent assignment for $\mathcal{I}'$ assigns vertex placements that are consistent with all edges of $\mathcal{I}$ except for (possibly) some set of rupture-isolating edges. However, by definition of rupture-isolating edges, each rupture-isolating edge is consistent with any pair of placements of its incident vertices, so these placements are consistent as well, and the assignment is also valid for $\mathcal{I}$.

    Since we disregard neither vertices nor placements, the instance remains nontrivial, and since we do not change the placement reachability system for the remaining edges, the instance remains edge-consistent.
\end{proof}
Regarding efficient truncation, we observe:
\begin{lemma} \label{lem:truncation_algo_ri_edges}
    Let $\mathcal{I}=(H_\mathcal{I}, \mathcal{S}_\mathcal{I}, \mathcal{M}_\mathcal{I})$ be a nontrivial edge-consistent restricted strong graph distance instance. We can truncate all rupture-isolating edges in $O(m_1m_2^2)$ time.

    If $\mathcal{I}$ is a nontrivial edge-consistent restricted weak graph distance instance instead, we can truncate all rupture-isolating edges in $O(m_1m_2)$ time.
\end{lemma}
\begin{proof}
    For the strong graph distance, we iterate over each $M_e^\mathcal{I}$ and test whether each pair of placements is contained.

    For the weak graph distance, as discussed before, we assume that the reachability information is stored in the form of placement components. Then we just need to check for each edge whether it has just one placement component, which can be done efficiently. In fact, if we have direct access to a list of placement components per edge of $H_\mathcal{I}$, this can even be done in constant time per edge, but performing steps 1-3 of \cref{alg:gda} to compute $\canonicalinstancewgd$ takes $O(m_1m_2)$ time anyway.
\end{proof}
In contrast to rupture-isolating vertices, we do not need multiple truncation iterations to remove all rupture-isolating edges, since disregarding other edges (or even vertices) does not impact whether an edge is rupture-isolating.

%% file: sections/blocking_tuples.tex
\subsection{Blocking Families of Placements} \label{subsec:blocking_placement_families}
We now introduce a stronger notion of placement (in)validity. This is inspired by \cref{subfig:immersed_graphs_placements}: Although every vertex has two (weakly) valid placements, there is no placement of $G_1$ onto~$G_2$. Whenever we fix any placement of a vertex and repeat the recursive pruning from \cref{alg:gda}, no vertex retains a (weakly) valid placement. Placements with this property cannot be part of a graph mapping $s \colon G_1 \rightarrow G_2$ that realizes $\dwsgd(G_1, G_2) \leq \varepsilon$, even though by \cref{def:placements}, they are (weakly) valid. 
This notion can be generalized to families of placements:

\begin{definition} \label{def:blocking_nonblocking}
    Let $\mathcal{I}=(H_\mathcal{I}, \mathcal{S}_\mathcal{I}, \mathcal{M}_\mathcal{I})$ be a nontrivial edge-consistent restricted strong/weak graph distance instance, and let $F=\{C_{v_1}, \dots, C_{v_k}\}$ be a family of placements of distinct vertices $v_1, \dots, v_k \in V_\mathcal{I}$ under $\mathcal{I}$. If, after marking the placements of each $v_i \in V_\mathcal{I}$ invalid except for $C_{v_i}$ and repeating the pruning step (according to $\mathcal{I}$), some vertex $v \in V_\mathcal{I}$ does not retain a placement, we call $F$ \emph{blocking} for $\mathcal{I}$. Otherwise, we call the family $F$ \emph{nonblocking}.  We say that $V(F) := \{v_1, \dots, v_k\}$ is the \emph{vertex set} of $F$. 
  
    If $\{C_v\}$ is a blocking family of a single placement, we say that $C_v$ is a \emph{blocking placement}. When $F$, $F'$ are families of placements with $F \subseteq F'$, we say that $F'$ is an \emph{extension} of $F$ (resp., that $F$ is a \emph{restriction} of $F'$).
\end{definition}
\begin{observation} \label{obs:blocking_extensions_nonblocking_restrictions}
    If $F$ is blocking for $\mathcal{I}$, then so is every extension of $F$. If $F$ is nonblocking for $\mathcal{I}$, then so is every restriction of $F$.
\end{observation}
For example, in \cref{subfig:immersed_graphs_placements}, both $C_u$ and $C_u'$ are blocking placements of $u$. Blocking families can be viewed as (encodings of) partial graph mappings for which we can immediately decide that no extension into a consistent graph placement is possible. Conversely, nonblocking families encode partial graph mappings for which the partial information may not be sufficient to (immediately) decide their extensibility into a graph placement.

In particular, no blocking placement can be part of a consistent graph mapping that realizes $\dwsgd(G_1, G_2) \leq \varepsilon$, and we have:
\begin{lemma}\label{lem:removing_blocking_placements_is_sound}
    Let $\mathcal{I}=(H_\mathcal{I}, \mathcal{S}_\mathcal{I}, \mathcal{M}_\mathcal{I})$ be a nontrivial edge-consistent restricted strong/weak graph distance instance, and let $C_v$ be a blocking placement of some $v \in V_\mathcal{I}$. Then, the refinement ${\mathcal{I}'}$ of $\mathcal{I}$ that is obtained by disallowing $C_v$ and then repeating the pruning step on the resulting placement system is locally sound and edge-consistent.
\end{lemma}
Before we prove the above lemma, we observe the following useful property:
\begin{observation}\label{obs:nonblocking_families_vs_consistent_assignments}
    Let $\mathcal{I}=(H_\mathcal{I}, \mathcal{S}_\mathcal{I}, \mathcal{M}_\mathcal{I})$ be a nontrivial edge-consistent restricted strong resp.\ weak graph distance instance. Then, there is a one-to-one correspondence between consistent assignments for $\mathcal{I}$ and nonblocking families with vertex set $V_\mathcal{I}$.
\end{observation}
\begin{proof}[Proof of \cref{obs:nonblocking_families_vs_consistent_assignments}]
    If $F$ assigns each vertex a placement, exactly one placement remains valid per vertex before repeating the pruning step. Since $F$ is nonblocking, every vertex retains a valid placement after repeating the pruning step, which means that for any two adjacent vertices, their placements under $F$ are mutually reachable in $\mathcal{I}$, which is exactly the definition of consistent assignments. Conversely, in a consistent assignment, every vertex of $V_\mathcal{I}$ is assigned a placement such that the assigned placements of adjacent vertices are mutually reachable under $\mathcal{I}$. If we restrict to these placements and repeat the pruning step, every placement remains valid because by definition, the only remaining placement of each adjacent vertex must have been mutually reachable under $\mathcal{I}$.
\end{proof}
\begin{proof}[Proof of \cref{lem:removing_blocking_placements_is_sound}]
    Edge-consistency is immediate because the last step of the procedure is repeating the pruning step which removes all placements that would contradict edge-consistency.
    
    By \cref{obs:nonblocking_families_vs_consistent_assignments}, we know that there is a one-to-one correspondence between consistent assignments and nonblocking families. In particular, a consistent assignment for $\mathcal{I}$ that utilizes $C_v$ would be a nonblocking extension of $C_v$, a contradiction to \cref{obs:blocking_extensions_nonblocking_restrictions}.

    Similarly, if a vertex placement $C_w$ of some vertex $w$ gets pruned in the pruning step subsequent to disallowing $C_v$, this means that $C_w$ (transitively) relies on $v$ being placed onto $C_v$ for its validity in $\mathcal{I}$. Since no consistent assignment may use $C_v$, we may conclude that no consistent assignment for $\mathcal{I}$ may use $C_w$ either. Thus, any consistent assignment for $\mathcal{I}$ is a consistent assignment for $\mathcal{I}'$ and vice versa.
\end{proof}

Thus, we can immediately restrict our attention to nonblocking placements instead of valid placements, yielding a lower number of remaining placements and thus, less choices, which is particularly useful for algorithms based on exhaustive search. Similar to \cref{lem:truncation_algo_wgd}, the resulting instance may be trivial, but here, triviality results from some vertex not retaining a placement, i.e. a trivially infeasible instance. Utilizing the pruning step of \cref{alg:gda} to identify blocking families of placements yields:
\begin{lemma} \label{lem:deciding_nonblocking_families}
    Let $\mathcal{I}$ be a nontrivial edge-consistent restricted strong resp.\ weak graph distance instance. For a given family $F$ of placements, we can decide in $O(m_1m_2^2)$ time whether $F$ is blocking for a strong graph distance instance, and in $O(m_1m_2)$ time for the weak graph distance.
\end{lemma}

\begin{figure}[h]
    \centering
    \begin{minipage}[b]{.42\linewidth}
        \centering
        \includegraphics[page=1,width=\textwidth]{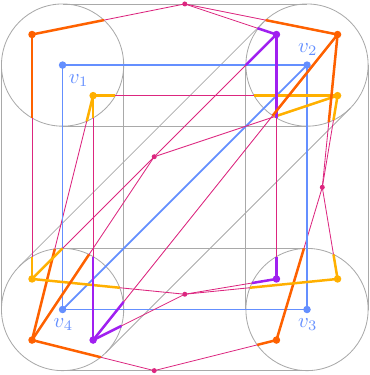}
        \subcaption{Initially, the orange placement of $v_2$ and the purple placement of $v_4$ are blocking}\label{subfig:blocking_propagation_a}
    \end{minipage}
    \hspace{1cm}
    \begin{minipage}[b]{.42\linewidth}
        \centering
        \includegraphics[page=2,width=\textwidth]{assets/blocking_propagation_2.pdf}
        \subcaption{After pruning the blocking placements, the yellow placement of $v_3$ is now blocking}\label{subfig:blocking_propagation_b}
    \end{minipage}
    \caption{Graphs $G_1$ (blue) and $G_2$ (red, placements in orange, purple and yellow) where a placement becomes blocking only after deleting some set of blocking placements.
    }
    \label{fig:blocking_propagation}
\end{figure}

To find all nonblocking placements, we could just call \cref{lem:deciding_nonblocking_families} on each placement, obtaining an $O(n_1m_1m_2^3)$ time algorithm for the strong graph distance and an $O(n_1m_1m_2^2)$ time algorithm for the weak graph distance. However, like rupture-isolation of vertices, blocking placements can propagate, cf. \cref{fig:blocking_propagation}. Thus, we need an efficient way to prune also the transitively blocking placements.

As we will discuss in \cref{subsubsec:terminology_gd_vs_csp}, an analogue of blocking placements is known in CSP literature as \emph{singleton arc consistency}, and we can adapt the optimal algorithm for that problem from \cite{BESSIERE200829}, obtaining the same running time as for a single pass as described above:
\begin{lemma} \label{lem:finding_nonblocking_placements}
    Let $\mathcal{I}=(H_\mathcal{I}, \mathcal{S}_\mathcal{I}, \mathcal{M}_\mathcal{I})$ be a nontrivial edge-consistent restricted strong resp.\ weak graph distance instance. We can refine $\mathcal{I}$ to obtain an edge-consistent instance $\mathcal{I}'=(H_{\mathcal{I}'}, \mathcal{S}_{\mathcal{I}'}, \mathcal{M}_{\mathcal{I}'})$ such that $H_\mathcal{I}=H_{\mathcal{I}'}$, each $S_{\mathcal{I}'}(v) \subseteq S_\mathcal{I}(v)$, the refinement is locally sound and such that $\mathcal{I}'$ contains no blocking placements.

    This refinement takes $O(n_1m_1m_2^3)$ time for restricted strong graph distance instances, and $O(n_1m_1m_2^2)$ time for restricted weak graph distance instances. 
\end{lemma}
\begin{proof}
    We briefly explain the central idea of \cite{BESSIERE200829}, adapted to our notation of placements and graph distances: Instead of doing multiple iterative pruning steps for blocking placements, we first create a copy of $\mathcal{I}$ for each placement, as well as a pointer from each placement $C$ to its corresponding placement in each copy.

    Then, we decide on each copy individually whether its corresponding placement $C$ is blocking by marking all other placements of its vertex invalid and repeating the pruning step. Whenever that is the case for some $C$, we mark $C$ invalid in all other copies in which it survived up until the current point, and resume the pruning on the copies where it did still exist, starting at $C$. If after these updates, the copy for some other placement $C'$ has a vertex that does not retain a placement, we have to mark $C'$ (transitively) blocking as well, starting the appropriate propagation. This way, the total work for the pruning in each copy is still bounded by $O(m_1m_2^2)$ for the strong graph distance resp. $O(m_1m_2)$ for the weak graph distance, since each placement may only get deleted once in each copy. Since we have $O(n_1m_2)$ many copies, the claimed bounds follow.
    Thus, we obtain a list of placements that we may remove from $\mathcal{I}$ and then repeat the pruning step to construct the instance $\mathcal{I}'$.
    
    Next, we discuss the claims regarding $\mathcal{I}'$: Edge-consistency is immediate since we conclude with a pruning step. For soundness, we can consider any topological ordering of the deleted placements, and then simulate incrementally deleting the placements via \cref{lem:removing_blocking_placements_is_sound}. This results in the same remaining instance as deleting all placements at once and then calling the pruning step, so $\mathcal{I}'$ is sound.

    Lastly, assume that $\mathcal{I}'$ had a blocking placement $C$. Since we ran the pruning step on the copy where $C$ had been fixed, $C$ cannot have been blocking from the beginning. Thus, there must be some set of placements that exist in $\mathcal{I}$, but not in $\mathcal{I}'$, such that $C$ is nonblocking when the set of placements is allowed, but blocking when it is disallowed. However, since we resumed the pruning step on $C$'s copy whenever a placement was found to be blocking, the placement sets that were still considered valid for each $v \in V_\mathcal{I}$ in $C$'s copy are subsets of the placement sets that are still considered valid in $\mathcal{I}'$. Thus, after some iteration, we would have identified $C$ as blocking via its copy and it would have been removed. 
\end{proof}
In a way, the notion of blocking placements can be seen as a natural counterpart of rupture-isolation: While we can remove rupture-isolating vertices and edges from closer consideration since they are \emph{always} consistently placeable in any partial graph mapping for the truncated instance, we can remove blocking placements from consideration as they can \emph{never} be part of a consistent graph mapping. %

Next, we discuss how (non)blocking families can be useful for deciding the graph distances. First, we formalize how nonblocking families correspond to (partial) graph mappings:
\begin{lemma}
\label{lem:nonblocking_extraction_property}
    Let $\mathcal{I}=(H_\mathcal{I}, \mathcal{S}_\mathcal{I}, \mathcal{M}_\mathcal{I})$ be a nontrivial edge-consistent restricted strong/weak graph distance instance, and let $f$ be a consistent assignment for $\mathcal{I}$. Then, any family of placements of vertices under $f$ is nonblocking.

    In particular, by setting $\mathcal{I}=\canonicalinstancesgd$ resp. $\mathcal{I}=\canonicalinstancewgd$, we have that for any graph mapping $s \colon G_1 \rightarrow G_2$ that realizes $\dwsgd(G_1, G_2) \leq \varepsilon$, any family of placements under $s$ is nonblocking. 
\end{lemma}
\begin{proof}
    By \cref{obs:nonblocking_families_vs_consistent_assignments}, the family that contains all placements under $f$ is necessarily nonblocking. By \cref{obs:blocking_extensions_nonblocking_restrictions}, the same holds for all restrictions of that family.

    The additional claims regarding the canonical instances follow via \cref{obs:graph_mappings_vs_canonical_instances}.
\end{proof}
We observe that a nonblocking family of placements can always be extended to include acyclic connected components of the remaining graph (i.e., the graph obtained when disregarding the vertices for which placements are contained in the nonblocking family):
\begin{lemma}
\label{lem:nonblocking_extension_include_acyclic_cc}
    Let $\mathcal{I}$ be a nontrivial edge-consistent restricted strong/weak graph distance instance. If $F$ is a nonblocking family for $\mathcal{I}$ and $W \subseteq V_\mathcal{I}$ is the vertex set of an acyclic connected component of $H_\mathcal{I}[V_\mathcal{I} \backslash V(F)]$, then there exists a nonblocking extension of $F$ with vertex set $V(F) \cup W$.
\end{lemma}
\begin{proof}
    We select an arbitrary $v \in W$ as the ``root''. Since $F$ is nonblocking, $v$ retains at least one placement $C_v$ after restricting (pruning) all placements according to $F$. By edge-consistency, $C_v$ allows placing each neighbor of $v$ onto a mutually reachable placement as well (both the neighbors from $V(F)$ and those from $W$). This process can be iterated top-down as in \cite[Lemma 6]{AKITAYA2021101743}, obtaining a consistent placement for all vertices in $W$. Crucially, whenever we consider the placement of a neighbor that is contained in $V(F)$, that placement was the only remaining placement of the vertex prior to the pruning step, so it is guaranteed to be compatible with all remaining choices. Since we do not restrict the placement choices of the vertices in $V(F)$ any further, invalidity may not propagate to a vertex outside $W$.
\end{proof}

\begin{corollary}
\label{cor:nonblocking_extension_fvs_to_v1}
    Let $\mathcal{I}$ be a nontrivial edge-consistent restricted strong/weak graph distance instance. If $F$ is a nonblocking family whose vertex set is a feedback vertex set $\kappa$ of $H_\mathcal{I}$, then there exists a nonblocking extension of $F$ whose vertex set is $V_\mathcal{I}$.
\end{corollary}
\begin{proof}
    Follows by iteratively applying \cref{lem:nonblocking_extension_include_acyclic_cc}, since every connected component of $H_\mathcal{I}[V_\mathcal{I} \backslash \kappa]$ is acyclic (and remains so after extending $\kappa$).
\end{proof}

\begin{theorem}
\label{thm:nonblocking_theorem_g1}
   Let $\mathcal{I}$ be a sound nontrivial edge-consistent restricted strong/weak graph distance instance. The following statements are equivalent:
    \begin{enumerate}[(a)]
        \item $\dwsgd(G_1, G_2) \leq \varepsilon$.
        \item There exists some $v \in V_\mathcal{I}$ such that there is a nonblocking family with vertex set $V_\mathcal{I} \backslash \{v\}$.
        \item There is a nonblocking family with vertex set $V_\mathcal{I}$.
        \item For every subset $W \subseteq V_\mathcal{I}$, there is a nonblocking family with vertex set $W$.
        \item For every fvs $\kappa$ of $H_\mathcal{I}$, there is a nonblocking family with vertex set $\kappa$.
        \item There exists a nonblocking family whose vertex set is an fvs of $H_\mathcal{I}$.
    \end{enumerate}
\end{theorem}
\begin{proof}
    We prove a cycle of implications.

    ``(a) $\Rightarrow$ (b)'': Any graph mapping $s \colon G_1 \rightarrow G_2$ that realizes $\dwsgd(G_1, G_2) \leq \varepsilon$ directly gives rise to a placement family with vertex set $V_1$ for $\canonicalinstancesgd$ resp. $\canonicalinstancewgd$, by choosing the set of placements onto which the vertices are mapped under $s$. By \cref{lem:nonblocking_extraction_property}, this family $F$ is necessarily nonblocking. By soundness, all placements of vertices of $V_\mathcal{I}$ under $s$ are still contained in $\mathcal{S}_\mathcal{I}$ and give rise to a consistent assignment of $\mathcal{I}$, and by \cref{obs:nonblocking_families_vs_consistent_assignments}, the corresponding family $F_\mathcal{I}$ is nonblocking for $\mathcal{I}$. Using \cref{obs:blocking_extensions_nonblocking_restrictions}, we see that the restriction of $F_\mathcal{I}$ to $V_\mathcal{I}\backslash \{v\}$ is nonblocking for arbitrary $v \in V_\mathcal{I}$.

    ``(b) $\Rightarrow$ (c)'': If $F$ is a nonblocking family with vertex set $V_\mathcal{I} \backslash \{v\}$ for some $v$, then each $w \in N_\mathcal{I}(v)$ is assigned a specific placement in $F$. Since $F$ is nonblocking, $v$ retains at least one placement when restricting the placement choices of the other vertices according to $F$ and repeating the pruning step. By definition of (weak) validity and since each $w \in N_\mathcal{I}(v)$ retains only a single placement, any remaining placement of $v$ is guaranteed to be consistent with $F$.

    ``(c) $\Rightarrow$ (d)'': Let $F$ be a nonblocking family with vertex set $V_\mathcal{I}$, and let $W \subseteq V_\mathcal{I}$ be an arbitrary subset. By \cref{obs:blocking_extensions_nonblocking_restrictions}, the restriction of $F$ to $W$ is nonblocking.

    ``(d) $\Rightarrow$ (e)'': Trivial.

    ``(e) $\Rightarrow$ (f)'': Trivial.

    ``(f) $\Rightarrow$ (a)'': Let $F$ be a nonblocking family whose vertex set is an fvs of $H_\mathcal{I}$. By \cref{cor:nonblocking_extension_fvs_to_v1}, there exists a nonblocking extension $F'$ of $F$ with vertex set $V_\mathcal{I}$. By \cref{obs:nonblocking_families_vs_consistent_assignments}, this corresponds to a consistent assignment for $\mathcal{I}$. Because $\mathcal{I}$ is sound, this can be extended to a consistent assignment of $\canonicalinstancesgd$ (resp. $\canonicalinstancewgd$), which in turn corresponds to a graph mapping due to \cref{obs:graph_mappings_vs_canonical_instances}.
\end{proof}

\begin{lemma}
\label{lem:merge_property_nonblocking_families} Let $\mathcal{I}$ be a nontrivial edge-consistent restricted strong/weak graph distance instance, and let $F_1$ and $F_2$ be nonblocking families for $\mathcal{I}$ such that both of the following properties hold:
\begin{enumerate}
    \item For each $v \in V(F_1) \cap V(F_2)$, $F_1$ and $F_2$ contain the same placement of $v$. \hfill \emph{(Consistency)}
    \item No pair of vertices $v \in V(F_1)$, $w \in V(F_2)$ belongs to the same connected component of $H_\mathcal{I}[V_\mathcal{I}\backslash (V(F_1) \cap V(F_2))]$. \hfill \emph{(Separation)}
\end{enumerate}
Then, the family $F_1 \cup F_2$ is nonblocking.
\end{lemma}
\begin{proof}
    We can iteratively enforce using the placements from $F_1 \cup F_2$, starting with the placements from $F_1 \cap F_2$. Since this is a restriction, \cref{obs:blocking_extensions_nonblocking_restrictions} implies that $F_1 \cap F_2$ is nonblocking, and thus, all vertices will retain (weakly) valid placements after repeating the pruning step.

    Afterwards, we can insert the placements from $F_1 \backslash F_2$. Since $F_1$ is nonblocking, the subsequent pruning step will not cause any vertex to retain no (weakly) valid placement. Also, since each vertex from $V(F_1 \cap F_2)$ was placed on a specific placement in our first phase (and this placement is consistent with the placements we insert in the second phase), they will continue to retain exactly their placement from $F_1 \cap F_2$. In particular, during this phase, no ruptures propagate from $V(F_1)$ to $V(F_2)$, since $V(F_1)$ is only connected to $V(F_2)$ through vertices in $V(F_1 \cap F_2)$, and the valid placements of these vertices do not change in the second phase as argued above.

    Similarly, we can argue that if we insert the placements from $F_2 \backslash F_1$ in a third phase, no ruptures will propagate to $V(F_1)$, and thus, $F_1 \cup F_2$ is nonblocking for $\mathcal{I}$.
\end{proof}

\subsection{Preprocessing order}
In the previous subsections, we have seen that we can safely remove rupture-isolating vertices (\cref{lem:rupture_isolation_can_be_used_for_wgd,lem:truncation_algo_wgd,lem:deciding_rupture_isolation_sgd}), rupture-isolating edges (\cref{lem:truncation_algo_ri_edges}) and blocking placements (\cref{lem:finding_nonblocking_placements}). For rupture-isolating vertices and blocking placements, we observed that to truly remove all rupture-isolating vertices resp. blocking placements, we need to somehow iterate within our preprocessing steps because vertices can be transitively rupture-isolating and placements can be transitively blocking. Naturally, the question arises of whether similar observations apply to the order of our preprocessing steps: For instance, could a vertex become rupture-isolating by removing a set of rupture-isolating edges or vice versa? If that was the case for all ordered pairs of preprocessing steps, then it might be impossible to preprocess the graph with just one, or even a constant number of executions of each preprocessing algorithm to produce a refined instance that retains neither rupture-isolating vertices nor rupture-isolating edges nor blocking placements. Luckily, this is not the case, which is what we show in the following:

\begin{lemma}
    Let $\mathcal{I}=(H_\mathcal{I}, \mathcal{S}_\mathcal{I}, \mathcal{M}_\mathcal{I})$ be a nontrivial edge-consistent restricted strong/weak graph distance instance that contains no blocking placements. If ${\mathcal{I}'}=(H_{\mathcal{I}'}, \mathcal{S}_{\mathcal{I}'}, \mathcal{M}_{\mathcal{I}'})$ is an edge-consistent refinement of $\mathcal{I}$ that is induced by deleting some set of rupture-isolating vertices or rupture-isolating edges from $H_\mathcal{I}$, then ${\mathcal{I}'}$ contains no blocking placements.
\end{lemma}
\begin{proof}
    Assume ${\mathcal{I}'}$ had a blocking placement $C_v$ of some vertex $v$. For contradiction, we show that $C_v$ is blocking in $\mathcal{I}$ as well. For that, we show that any placement that gets pruned when we restrict $v$ to $C_v$ and repeat the pruning step on $\mathcal{I}'$ also gets pruned when we do the same on $\mathcal{I}$.

    To that end, let $C_1, \dots, C_p$ denote the sequence of deleted placements when calling the pruning step on $\mathcal{I}'$ after restricting $v$ to $C_v$. Since for all $v \in V_{\mathcal{I}'} \subseteq V_\mathcal{I}$, we have that $S_\mathcal{I}(v)=S_{\mathcal{I}'}(v)$, we know that at least one $C$ in this sequence does not get pruned when calling the pruning step on $\mathcal{I}$ after fixing $C_v$, because otherwise, $C_v$ would be blocking for $\mathcal{I}$ as well. Let $C_i$ denote the first such placement in the sequence.

    At the point where $C_i$ gets pruned, by definition of the pruning step, some neighbor of $C_i$ has no placement that is mutually reachable from $C_i$. However, for all vertices $v \in V_{\mathcal{I}'}$, we have that $S_\mathcal{I}(v)=S_{\mathcal{I}'}(v)$, and for all edges in $E_{\mathcal{I}'} \subseteq E_\mathcal{I}$, we have that $M_e^\mathcal{I} = M_e^{\mathcal{I}'}$, so the initial sets of placements for all remaining vertices and reachability information for all remaining edges are the same. Thus, either $C_i$ would get pruned for $\mathcal{I}$ as well, contradicting our assumption that $C_i$ is a placement that would not get pruned for $\mathcal{I}$, or some placement $C_j$, $j < i$, that $C_i$ relies on for its validity, gets pruned in $\mathcal{I}'$ but not in $\mathcal{I}$, contradicting our choice of a minimal such $C_i$.

    Thus, any placement that gets pruned in $\mathcal{I}'$ gets pruned in $\mathcal{I}$ as well, and thus $C_v$ would have been blocking for $\mathcal{I}$.
\end{proof}

\begin{lemma}
    Let $\mathcal{I}=(H_\mathcal{I}, \mathcal{S}_\mathcal{I}, \mathcal{M}_\mathcal{I})$ be a nontrivial edge-consistent restricted strong/weak graph distance instance that contains no rupture-isolating edges. If $\mathcal{I}'=(H_{\mathcal{I}'}, \mathcal{S}_{\mathcal{I}'}, \mathcal{M}_{\mathcal{I}'})$ is an edge-consistent refinement of $\mathcal{I}$ that is induced by deleting some set of rupture-isolating vertices from $\mathcal{I}$, then $\mathcal{I}'$ contains no rupture-isolating edges.
\end{lemma}
\begin{proof}
    $E_{\mathcal{I}'} \subseteq E_\mathcal{I}$, and since removing rupture-isolating vertices does not impact the placement systems nor the mutual reachability systems of remaining vertices/edges, for each $e = \{u,v\} \in E_{\mathcal{I}'}$, we have that $S_\mathcal{I}(u) = S_{\mathcal{I}'}(u)$ and $S_\mathcal{I}(v) = S_{\mathcal{I'}}(v)$ as well as $M_e^{\mathcal I} = M_e^{\mathcal{I}'}$. Thus, any edge $e = \{u,v\} \in E_{\mathcal{I}'}$ where $M_e^{\mathcal{I}'} = S_{\mathcal{I}'}(u) \times S_{\mathcal{I'}}(v)$ would also have $M_e^\mathcal{I} = S_{\mathcal{I}}(u) \times S_{\mathcal{I}}(v)$ and thus be rupture-isolating in $\mathcal{I}$, a contradiction.
\end{proof}
Thus, the following order of preprocessing steps ensures that each preprocessing step needs to be performed only once and we still obtain an instance that retains no placements, edges or vertices that would get removed in repeated preprocessing steps:
\begin{enumerate}
    \item Prune blocking placements
    \item Truncate rupture-isolating edges
    \item Truncate rupture-isolating vertices
\end{enumerate}
In fact, even if we choose any two preprocessing steps and omit the third one, the above results imply that executing them in this order ensures that repeating neither of these two preprocessing steps would further refine the instance.

%% file: sections/formulation_as_csp.tex
\subsection{Formulation as a Canonical Binary CSP Instance} \label{subsec:formulation_as_canonical_csp}
In \cref{thm:wgd_fpt_tw_l}, we utilize the following reduction to the binary constraint satisfaction problem (CSP), cf. \cref{def:csp}. A reverse reduction has been described in \cite[Theorem 2]{AKITAYA2021101743}.
\begin{definition} \label{def:canonical_csp}
    Let $\mathcal{I}$ be a nontrivial edge-consistent restricted strong/weak graph distance instance. We define the \emph{canonical CSP} for $\mathcal{I}$ as the binary constraint satisfaction problem $\mathcal{P}(\mathcal{I})$ with variable set $X:=V_\mathcal{I}$, variable domains $D(v) := S_\mathcal{I}(v)$, and constraints $R_{v,w}=M_e^\mathcal{I}$ for each $\{v, w\} \in E_\mathcal{I}$.
\end{definition}
We slightly abuse notation and refer to vertices and their corresponding variables as well as to placements and their corresponding values in the variable domains synonymously. We note that the encoding of a restricted instance is combinatorially equivalent to its corresponding canonical CSP. However, geometric observations about (realistic) input graphs, such as large portions getting removed in our preprocessing, could imply simpler structures of the CSP which in turn imply additional tractability results. Thus, we believe that thinking about restricted graph distance instances instead of binary CSPs for Sections 2.1 through 2.3 has its merit. Next, we show that understanding the instance as a CSP preserves feasibility:

\begin{restatable}{theorem}{correspondencerestrictedcanonicalcsp} \label{thm:correspondence_restricted_csp_wgd}
    Let $\mathcal{I}$ be a nontrivial edge-consistent restricted strong/weak graph distance instance, and let $\mathcal{P}(\mathcal{I})$ denote the canonical CSP for $\mathcal{I}$ (cf. \cref{def:canonical_csp}). Then, $\mathcal{P}(\mathcal{I})$ is satisfiable if and only if there is a consistent assignment for $\mathcal{I}$.
\end{restatable}
\begin{proof}
    Unsurprisingly, we can even show that there is a one-to-one correspondence between satisfying assignments for $\mathcal{P}(\mathcal{I})$ and consistent assignments for $\mathcal{I}$:

    Thus, let $\alpha$ be a satisfying assignment for $\mathcal{P}(\mathcal{I})$. By construction of the variable domains, $\alpha$ assigns each $v \in V_\mathcal{I}$ one of its placements $C_v \in S_\mathcal{I}(v)$. Since $\alpha$ satisfies all constraints of $\mathcal{P}(\mathcal{I})$, we have that for each edge $\{u,v\}$ of $H_\mathcal{I}$, the placements $\alpha(u)$ and $\alpha(v)$ are mutually reachable under $\mathcal{I}$. Thus, $\alpha$ can itself be considered the claimed consistent assignment $f$.

    Conversely, let $f$ assign each $v \in V_\mathcal{I}$ some $f(v) \in S_\mathcal{I}(v)$ such that the assigned placements of adjacent vertices are mutually reachable. By construction, $f$ is a feasible assignment for $\mathcal{P}(\mathcal{I})$. Moreover, since all constraints in $\mathcal{P}(\mathcal{I})$ are of the form 
    \begin{equation*}
        R_{v,w} := \{(C_v, C_w) \in D(v) \times D(w) \mid C_v, C_w \text{ are mutually reachable in $\mathcal{I}$}\},
    \end{equation*}
    all constraints are fulfilled because of our assumptions of $f$. Thus, $f$ can be understood as a satisfying assignment for $\mathcal{P}(\mathcal{I})$.
\end{proof}
In particular, we see that $\mathcal{P}(\canonicalinstancesgd)$ is satisfiable if and only if $\dsgd(G_1, G_2) \leq \varepsilon$, and $\mathcal{P}(\canonicalinstancewgd)$ is satisfiable if and only if $\dwgd(G_1, G_2) \leq \varepsilon$, and the same holds for sound refinements of each canonical restricted instance.

\subsubsection{Notes on Terminology: Graph Distance vs.\ CSP}
\label{subsubsec:terminology_gd_vs_csp}
Since the above reduction (together with the reverse reduction in \cite{AKITAYA2021101743}) essentially shows a combinatorial equivalence between restricted strong/weak graph distance instances and binary constraint satisfaction problems, we want to briefly discuss how our terminology relates to previous CSP terminology.

The analogue of our notion of rupture-isolating edges is known in CSP literature as an \emph{entailed constraint}, i.e., a constraint that is always satisfied for any value assignment of the involved variables \cite[Definition 1.19]{lecoutre_constraint_networks}. Similarly, an analogue of blocking placements is known as \emph{singleton arc consistency} \cite[Definition 3.29]{lecoutre_constraint_networks}.

To our knowledge, no direct analogue of rupture-isolating vertices has been considered in CSP literature. The notion of an \emph{eliminable variable} \cite[Definition 1.70]{lecoutre_constraint_networks} is strictly more general, as it describes any variable that can be disregarded without impacting the satisfiability. In graph distance terms, this would for instance include vertices that are transitively rupture-isolating or that only become rupture-isolating after deleting some set of blocking placements. Finding all eliminable variables is as hard as deciding the satisfiability of the CSP. Several less general properties than eliminable variables have been considered, such as the \emph{broken-triangle property} 
\cite[Definition 3.78]{lecoutre_constraint_networks} that can be decided in polynomial time.

Even for the terms that were previously known for constraint satisfaction problems, we feel that there is merit in considering the analogous graph distance terms instead, especially to be able to evaluate how prevalent the corresponding objects are in realistic networks. Even though any CSP can be understood as an equivalent strong/weak graph distance instance, we would typically expect realistic instances to be much more well-behaved and thus, expect our preprocessing to significantly reduce the complexity of an instance. Moreover, as we have seen for the weak graph distance, additional structural observations (in this case, \cref{obs:placement_components_are_a_rectangular_relation}) may imply tractability that is not true in general (cf. \cref{lem:conp-hardness-rupture-isolation-sgd}). Under structural or geometric assumptions about realistic networks (such as $c$-packedness), even stronger such results could hold. This is an interesting avenue for future research, as is trying to adapt and apply other known elimination/simplification terminology known for binary CSPs.

%% file: sections/tractability_results.tex
\section{Parameterized Complexity of Deciding the Graph Distances} \label{sec:tractability_results}
In this section, we present tractability as well as intractability results for deciding the strong and weak graph distance. We will always consider the decision problem for an arbitrary sound restricted instance $\mathcal{I}=(H_\mathcal{I}, \mathcal{S}_\mathcal{I}, \mathcal{M}_\mathcal{I})$ for the strong/weak graph distance. The complexity of the instance may depend on the chosen preprocessing steps such as disregarding rupture-isolating vertices (cf. \cref{lem:truncation_algo_wgd}) or edges (cf. \cref{lem:truncation_algo_ri_edges}) or blocking placements (cf. \cref{lem:removing_blocking_placements_is_sound,lem:finding_nonblocking_placements}), or any other sound refinement of $\canonicalinstancesgd$ resp. $\canonicalinstancewgd$. Thus, we will omit the time for the preprocessing steps in our results, since the results apply independent of the chosen preprocessing. Note that even if we do not  perform any optional preprocessing steps, we need at least $\Theta(m_1m_2^2)$ time to compute $\canonicalinstancesgd$ resp. $\Theta(m_1m_2)$ time to compute $\canonicalinstancewgd$. 

\cref{subsec:deciding_wgd_using_csp} contains our main complexity results that are based on the reduction to the constraint satisfaction problem, whereas \cref{subsec:parameterization_fvs} contains a simpler exhaustive algorithm based on feedback vertex sets along with several proposed heuristics to speed it up in practice, and \cref{subsec:parameterization_spike_deletion} proposes generalizing the feedback vertex set idea to exhaustively placing any set of vertices that contradict requirements of other tractability results such as the ones in \cite{AKITAYA2021101743} and \cite{wgd_walcom_2026}.

\subsection{Parameterization in the Treewidth Based on Constraint Satisfaction}
\label{subsec:deciding_wgd_using_csp}
The following lemma and theorem describe how to decide the graph distances using the canonical CSP formulation. For the lemma, we do not assume that $\mathcal{I}$ is a sound restriction, which is useful for instance when deciding placeability of each connected component in isolation, cf. \cref{obs:connected_components_are_independent}.
\begin{lemma}\label{lem:checking_feasibility_of_restricted_instance}
    Let $\mathcal{I}=(H_\mathcal{I}, \mathcal{S}_\mathcal{I}, \mathcal{M}_\mathcal{I})$ be a nontrivial edge-consistent restricted strong/weak graph distance instance. Further, let $\ell=\max_{v \in V_\mathcal{I}} |S_\mathcal{I}(v)|$, and let $\textnormal{tw}(H_\mathcal{I})$ denote the treewidth of $H_\mathcal{I}$. It can be decided in $O(T_{\text{T-dec}}(|H_\mathcal{I}|) + T_\mathcal{I} +m_1\ell^{\textnormal{tw}(H_\mathcal{I})+1})$ time whether $\mathcal{I}$ is feasible, where $T_\mathcal{I}$ is the time to construct $\mathcal{I}$, and $T_{\text{T-dec}}(|H_\mathcal{I}|)$ is the time to compute a tree decomposition of a graph with node-edge complexity equal to that of $H_\mathcal{I}$.
\end{lemma}
\begin{proof}
    Constructing the canonical CSP for $\mathcal{I}$ takes $O(m_1\ell^2)$ time. By \cref{thm:correspondence_restricted_csp_wgd}, $\mathcal{I}$ is feasible if and only if the canonical CSP is satisfiable.

    By construction, the primal graph of the canonical CSP is $H_\mathcal{I}$ and in particular, has the same treewidth. Further, each variable domain size equals the number of placements of the corresponding vertex. Thus, the results on fixed-parameter tractability of CSPs parameterized in these two parameters \cite{freuder-csp,GOTTLOB200255} carry over, and thus the canonical CSP can be decided in $O(m_1\ell^{\textnormal{tw}(H_\mathcal{I})+1})$ time.
\end{proof}

\begin{theorem} \label{thm:wgd_fpt_tw_l}
    Let $G_1, G_2$ be immersed in $\RR^d$ and let $\varepsilon>0$. Further, let $\mathcal{I}$ denote a nontrivial, edge-consistent sound refinement of $\canonicalinstancesgd$ (resp. $\canonicalinstancewgd$). Additionally, let $\ell=\max_{v \in V_\mathcal{I}} |S_\mathcal{I}(v)|$, and let $\textnormal{tw}(H_\mathcal{I})$ denote the treewidth of $H_\mathcal{I}$.
    
    It can be decided in $O(T_{\text{T-dec}}(|H_\mathcal{I}|) +T_\mathcal{I} +m_1\ell^{\textnormal{tw}(H_\mathcal{I})+1})$ time whether $\dsgd(G_1, G_2) \leq \varepsilon$ (resp. $\dwgd(G_1, G_2) \leq \varepsilon$), where $T_\mathcal{I}$ is the time to construct $\mathcal{I}$ and $T_{\text{T-dec}}(|H_\mathcal{I}|)$ is the time to compute a tree decomposition of a graph with node-edge complexity equal to that of $H_\mathcal{I}$.
\end{theorem}
\begin{proof}
    By \cref{lem:checking_feasibility_of_restricted_instance}, we can decide in the claimed time bounds whether $\mathcal{I}$ is feasible. Since $\mathcal{I}$ is a sound refinement of the canonical restricted instance, $\mathcal{I}$ is feasible iff $\dsgd(G_1, G_2) \leq \varepsilon$ (resp. $\dwgd(G_1, G_2) \leq \varepsilon$).
\end{proof}
In general, $\ell = O(m_2)$, so the above algorithm is an XP algorithm when parameterized in just $\textnormal{tw}(H_\mathcal{I})$.

As mentioned in \cref{subsec:formulation_as_canonical_csp}, \cite{AKITAYA2021101743} contains a reverse reduction from binary CSP to the weak graph distance to prove the NP-hardness of the weak graph distance. In that reduction, the graph $G_1$ is a 1-subdivision (i.e., each edge is subdivided into exactly two edges by inserting a degree-2 vertex) of the primal graph of the binary CSP $\mathcal{P}$ (cf. \cref{def:csp}). In particular, the number of vertices and edges in $G_1$ is proportional to the number of constraints in $\mathcal{P}$. With these observations and a suitable geometric construction, we obtain the following theorem:

\begin{restatable}{theorem}{hardnesswgdsizeg} \label{thm:hardness_wgd_size_g1}
    For $G_1,G_2$ immersed in $\RR^2$, $\varepsilon > 0$, $G_1$ spike-free, approximating $\dsgd(G_1, G_2)$ or $\dwgd(G_1, G_2)$ up to any constant $\alpha \geq 1$ is W[1]-hard when parameterized in the size of $G_1$.
\end{restatable}
\begin{proof}
    We first describe the reduction to see hardness of the decision problem. The necessary modifications to see hardness of approximation are mentioned at the end of the proof.

    We begin by describing the reduction from \cite[Theorem 2]{AKITAYA2021101743} in a bit more detail: Given a binary CSP instance $\mathcal{P}$ with $n$ variables and $m$ constraints, they construct the (abstract) graph $G_1$ by adding a vertex $v_i$ for each variable $x_i$ of $\mathcal{P}$, and an edge $\{v_i, v_j\}$ between each pair of variables $x_i, x_j$ involved in a common constraint. The idea is to later construct $G_2$ such that each such ``constraint'' edge has to be mapped through some ``satisfying assignment'' edge, which encodes a pair of value assignments for both variables that satisfies the constraint. For technical reasons, they subdivide each edge by inserting a degree-2 vertex, since otherwise, the weak graph distance could backtrack and thus no longer encode a consistent assignment. They choose $\varepsilon=1$ and construct an embedding in which all $\varepsilon$-balls of vertices are separated by at least $2 \varepsilon$, and no $\varepsilon$-tube of an edge overlaps an $\varepsilon$-ball of a non-incident vertex. By definition, this means that $G_1$ will be spike-free.

    For the graph $G_2$, they consider the domain $D_i$ of each variable $x_i$, and they add $|D_i|$ many vertices within distance $\varepsilon$ of $v_i$, each associated with some $d \in D_i$. For each constraint on $x_i$, $x_j$, they connect exactly the pairs of values that are consistent with the constraint by adding an edge.

    They prove that through this construction, each edge can only be placed consistently iff each vertex is placed onto one of the values in its domain such that for each constraint, the pair of values is satisfying. The idea is that by placing the vertices sufficiently far apart, they make sure that any other path used to place an edge would induce a distance larger than $\varepsilon$. By definition, this just means that a graph mapping encodes a satisfying assignment and vice versa. 

    For the W[1]-hardness, recall that deciding a binary CSP is W[1]-hard when parameterized in the number 
    of constraints \cite{SAMER2010103}. Since we consider binary CSPs with $m$ constraints, we can conclude that at most $2m$ variables are involved in a constraint. Thus, if $\mathcal{P}$ contains more than  $2m$ variables, the remaining variables are unnecessary and we can identify and remove them in polynomial time to obtain an equivalent binary CSP $\mathcal{P}'$ with at most $2m$ variables. Since the number of vertices of $G_1$ in the above construction is exactly the sum of the numbers of variables and constraints in $\mathcal{P}'$, we can conclude that there are $O(m)$ vertices in $G_1$. There are also exactly $2m$ edges in $G_1$. Thus, the W[1]-hardness of deciding a binary CSP when parameterized in $m$ implies the W[1]-hardness of deciding the strong/weak graph distance when parameterized in $|G_1|$, even when $G_1$, $G_2$ are immersed in $\RR^2$ and $G_1$ is spike-free.

    Lastly, to see the hardness of approximation, let $\alpha \geq 1$ be an arbitrary constant. By choosing $\varepsilon' = \varepsilon/\alpha$ and placing the vertices of $G_2$ within distance $\varepsilon'$ of the corresponding vertices of $G_1$, the distance in the case where $\mathcal{P}$ is satisfiable is at most $\varepsilon/\alpha$, whereas the distance in the case where it is not remains larger than $\varepsilon$ by the same arguments as for the base reduction, which means that this reduction is $\alpha$-gap-producing.
\end{proof}
\cref{thm:hardness_wgd_size_g1} also implies that deciding the graph distances is W[1]-hard when parameterized in any graph parameter of $G_1$ (since any reasonable graph parameter can be bounded in terms of $|G_1|$). In particular, we do not hope to improve \cref{thm:wgd_fpt_tw_l} to run in FPT time when parameterized in the treewidth alone.

Also by reduction to CSP (\cref{def:canonical_csp}), we have the following special case that is polynomial-time decidable:
\begin{lemma} \label{lem:special_ptime_case_2_placements_wgd}
    Let $\mathcal{I}$ be a sound restricted strong (resp. weak) graph distance instance. If no vertex of $H_\mathcal{I}$ has more than 2 placements in $S_\mathcal{I}(v)$, it can be decided in polynomial time whether $\dsgd(G_1, G_2) \leq \varepsilon$ (resp. whether $\dwgd(G_1, G_2) \leq \varepsilon$).
\end{lemma}
\begin{proof}
    We observe that in the canonical binary CSP $\mathcal{P}(\mathcal{I})$, the size of the domain of each variable corresponds to the number of placements of the corresponding vertex. Thus, each variable has a domain of size at most two. A binary CSP with this property can be expressed as a 2-SAT instance and thus decided in polynomial time.
\end{proof}
This generalizes the claim from \cite[Lemma 5]{AKITAYA2021101743} in which a similar property is shown under the assumption that all internal vertices have at most \emph{one} placement. Note that we can always refine $\mathcal{I}$ to remove all leaves while preserving soundness due to \cref{cor:rupture_isolation_tree}, so this is a strict generalization.

%% file: sections/alternative_parameterizations.tex
\subsection{Alternative Parameterization using Feedback Vertex Sets}
\label{subsec:parameterization_fvs}
In the following, we consider a different parameterized approach to decide a restricted strong resp.\ weak graph distance instance $\mathcal{I}$. Instead of the treewidth, it uses the feedback vertex set size as a parameter. The idea is to take a minimum fvs $\kappa$ for each connected component of $H_\mathcal{I}$ and to try to exhaustively construct a nonblocking family for $\kappa$, which can then be extended to the entire connected component due to \cref{cor:nonblocking_extension_fvs_to_v1}. A simple version of this idea is shown in \cref{alg:deciding_wgd_using_ri}.

\begin{algorithm}[h]
    \caption{Deciding the Graph Distances using Feedback Vertex Sets}\label{alg:deciding_wgd_using_ri}
    \begin{algorithmic}[1]
        \State \textbf{for each} connected component $A$ of $H_\mathcal{I}$ \textbf{do}
        \State \quad $\kappa=\{v_1, \dots, v_k\} \gets \texttt{ComputeMinimumFVS}(A)$.
        \State \quad \textbf{for each} tuple $(C_{v_1}, \dots, C_{v_k})$ of placements of the $v_i \in \kappa$ under $\mathcal{I}$ \textbf{do}
        \State \quad \quad \textbf{for $i=1,\dots,k$ do} mark $C_{v_i}$ valid and all other placements of $v_i$ invalid.
        \State \quad \quad Repeat the pruning step of \Cref{alg:gda} on $A$ according to the updated placements.
        \State \quad \quad \textbf{if} all $v \in A$ retain a placement \textbf{then} mark $A$ ``successful''; \textbf{break}.
        \State \quad \quad Undo the changes from line 4 and 5.
        \State \quad \textbf{if} $A$ is not marked ``successful'' \textbf{then return false}.
        \State \textbf{return true}.
    \end{algorithmic}
\end{algorithm}
\begin{theorem} \label{thm:deciding_wgd_using_fvs}
    Let $\mathcal{I}=(H_\mathcal{I}, \mathcal{S}_\mathcal{I}, \mathcal{M}_\mathcal{I})$ denote a sound nontrivial edge-consistent restricted strong/weak graph distance instance. Further, let $k$ denote the maximum fvs size of a connected component of $H_\mathcal{I}$, and let $\ell$ denote the maximum number of placements of a vertex in $\mathcal{I}$. Then, \cref{alg:deciding_wgd_using_ri} correctly decides whether $\dsgd(G_1, G_2) \leq \varepsilon$ resp. whether $\dwgd(G_1, G_2) \leq \varepsilon$. The running time of \cref{alg:deciding_wgd_using_ri} is $O(T_\mathcal{I} + m_1(T_\kappa(|H_\mathcal{I}|, k)+\ell^{k+2}))$ for the strong graph distance and $O(T_\mathcal{I} + m_1(T_\kappa(|H_\mathcal{I}|, k)+\ell^{k+1}))$ for the weak graph distance, where $T_\mathcal{I}$ denotes the time to construct $\mathcal{I}$ and $T_\kappa(|H_\mathcal{I}|, k)$ denotes the time to compute a feedback vertex set of size $\leq k$ in a graph that is at most as complex (measured in the numbers of vertices and edges) as $H_\mathcal{I}$.
\end{theorem}
\begin{proof}
    The correctness follows from \cref{thm:nonblocking_theorem_g1} and \cref{lem:merge_property_nonblocking_families}: First, we see that for each connected component, the algorithm tries to construct a nonblocking family with the component's feedback vertex set as its vertex set. If these do exist for all components, then by repeatedly applying \cref{lem:merge_property_nonblocking_families}, we see that their union is a nonblocking family as well. Moreover, the union of feedback vertex sets for each connected component is a feedback vertex set for $H_\mathcal{I}$, and thus, by \cref{thm:nonblocking_theorem_g1}, the existence of a nonblocking family for this union implies $\dsgd(G_1, G_2) \leq \varepsilon$ resp. $\dwgd(G_1, G_2) \leq \varepsilon$.

    For the running time bound, observe that for each connected component $A$, we have $\leq\ell^k$ choices of placement tuples, and for each tuple, we need to call step 3 of \cref{alg:gda}, which takes $O(|E_A|\ell)$ time for the weak graph distance and $O(|E_A| \ell^2)$ time for the strong graph distance, where $E_A$ is the edge set of $A$. Thus, the total time for the calls to the pruning step is $O(m_1 \ell^{k+1})$ for the weak graph distance resp. $O(m_1 \ell^{k+2})$ for the strong graph distance across all connected components.
\end{proof}
As with \cref{thm:wgd_fpt_tw_l}, note that in general we may have $\ell = \Theta(m_2)$, so this result is an XP result when parameterized in $k$, and an FPT result when parameterized in both $k$ and $\ell$. Moreover, as mentioned in the preliminaries, the fvs size of any graph is at least its treewidth minus one, so \cref{alg:deciding_wgd_using_ri} is not a stronger tractability result than \cref{thm:wgd_fpt_tw_l}. However, its simpler structure allows for easier improvement through heuristics, which may be beneficial for realistic instances. In the remainder of this section, we briefly describe several such heuristics.

\subparagraph{Pruning and truncating after each assignment} By integrating the exhaustive placement of the feedback vertex set into a backtracking routine, we can reduce the number of placement combinations that have to be considered in the exhaustive search in multiple ways. We briefly explain the idea in the following: Consider a connected component $A$ of $H_\mathcal{I}$, and let $\kappa=\{v_1, \dots, v_f\}$ be the fvs that was computed for $A$. In \cref{alg:deciding_wgd_using_ri}, we would iterate over all combinations in $S_\mathcal{I}(v_1) \times \dots \times S_\mathcal{I}(v_f)$ and decide whether any such combination admits a consistent placement of $A$. Instead, we propose a nested iteration: First, we iterate over all placements of $v_1$. For each placement $C_{v_1}$, we mark all other placements of $v_1$ tentatively invalid and repeat the pruning step. If any vertex has no placements left, we know that $v_1$ cannot be placed onto $C_{v_1}$ in a graph placement, so we can immediately discard $C_{v_1}$. Otherwise, $v_1$ now retains a single (weakly) valid placement and is thus rupture-isolating with regard to its neighbors' placements that are still considered valid. Thus, we may also repeat \cref{alg:truncation_algorithm_wgd} resp. \cref{lem:truncation_algo_ri_edges} on $A$ to determine whether any more vertices or edges have become rupture-isolating. When these algorithms yield connected components $A_1, \dots, A_q \subseteq A \backslash \{v_1\}$, by similar arguments as in \cref{lem:merge_property_nonblocking_families}, $A$ can still\footnote{That is, under the requirement that $v_1$ is placed onto $C_{v_1}$} be placed consistently iff each $A_i$ in isolation can be placed consistently. Moreover, since $\kappa$ was a feedback vertex set for $A$, and since by \cref{cor:rupture_isolation_tree}, each $A_i$ is cyclic, $\kappa \cap A_i \neq \emptyset$ is a feedback vertex set for $A_i$, and since $v_1$ is not contained in any $A_i$, $\max_i |\kappa \cap A_i| \leq |\kappa|-q$. Thus, continuing on each $A_i$ in isolation using $\kappa \cap A_i$ instead of continuing on $A$ using $\kappa \backslash \{v_1\}$ decreases the number of interrelated exhaustive iterations (and thus the exponent) by at least $q-1$.

This process can be repeated for each component $A_i$ using its fvs $A_i \cap \kappa$. This may significantly reduce the number of combinations that need to be considered in multiple ways: First, as mentioned above, when vertices from $\kappa$ end up in different connected components throughout the iterative process, their placement choices are now independent, so they contribute to the running time additively instead of multiplicatively. Second, if after any pruning step, some vertex retains no (weakly) valid placement, the last choice can be discarded immediately (without attempting to place the remainder of $\kappa$), thus pruning an entire branch of the recursion tree. Third, by pruning after each assignment, we also make sure that whenever we place a vertex from $\kappa$, all its placements that are inconsistent with the placements that we already chose do not need to be considered, again pruning the entire corresponding branch of the recursion tree. When we additionally call \cref{lem:finding_nonblocking_placements}, we can furthermore remove all placements that have become blocking, which may also allow us to prune branches of the recursion tree (e.g., if some vertex retains multiple placements, but all of them are blocking).

\subparagraph{Optimality criteria for the fvs} In \cref{alg:deciding_wgd_using_ri}, we use a minimum feedback vertex set, i.e. we use the size of the fvs as optimality criterion. However, the running time of \cref{thm:deciding_wgd_using_fvs} depends on the possible combinations of placements rather than the number of vertices. For example, two vertices that each have two placements need less exhaustive choices ($2 \cdot 2 = 4$ combinations) than a single vertex with five placements.

Thus, it is desirable to find a feedback vertex set such that the product of the numbers of placements of its vertices under $\mathcal{I}$ is minimal. For that, we can first transform the problem into an additive weighted feedback vertex set problem by defining the weight function $w \colon V_\mathcal{I} \rightarrow \RR_{>0}, v \mapsto \log_2(|S_\mathcal{I}(v)|)$. Since vertices with exactly one placement are trivially rupture-isolating (cf. \cref{obs:trivial_conditions_ri}), we may assume that such vertices have been pruned and thus, each $v \in V_\mathcal{I}$ has at least two placements and $w(v) \geq 1$. In the scenario of \cref{thm:deciding_wgd_using_fvs}, we know that there is a feedback vertex set of multiplicative weight $\leq \ell^k$. The equivalent additive weighted fvs would thus have weight $\leq k \log_2 \ell =:p$. In this situation, finding a feedback vertex set of (additive) weight $q \leq p$, if it exists, is possible in $O((\frac{24 \log q}{\log \log q} +12)^q n_1^\omega)$ time due to \cite{raman_faster_fpt_fvs_weighted}, where $n_1^\omega$ is the time needed to multiply two $n_1 \times n_1$ matrices. Thus, we can compute a (near-)minimal weighted fvs and use that instead of an fvs with a minimum number of vertices. However, note that $(\frac{24 \log p}{\log \log p} +12)^p = 2^{\Theta(p \log \log p)}=\ell^{\Theta(k\log \log (k \log \ell))}$. Thus, searching for some fvs of weight $k \log \ell$ leads to a running time that is worse by a log-log-exponential factor (in $k \log \ell$) than the worst-case bound of \cref{thm:deciding_wgd_using_fvs}. Instead, we can search for suitably smaller values, finding either a near-optimal fvs, or the information that no fvs can be computed that is significantly better than the worst-case bound we would have for \cref{thm:deciding_wgd_using_fvs} using a minimum-size feedback vertex set. It seems practical to first compute a regular minimum-size fvs as described in \cref{thm:deciding_wgd_using_fvs}, compute its weight under the above weight function, and correspondingly use a smaller value for the first call to the weighted fvs decision algorithm. Lastly, we note that if we approximate the optimal fvs up to a constant summand (e.g., up to the nearest integer), the feedback vertex set that we get has an asymptotically optimal number of potential placement tuples. Thus, we need at most $O(\log(k \log \ell))$ calls to the weighted fvs decision algorithm to find an asymptotically optimal weighted fvs.

\subparagraph{Incorporating other algorithms} \cref{alg:deciding_wgd_using_ri} decides for each connected component of $H_\mathcal{I}$ in isolation whether that connected component can be placed consistently. The exponential-time scheme that we use in~\cref{alg:deciding_wgd_using_ri} resp.~\cref{thm:deciding_wgd_using_fvs} is guaranteed to work regardless of a component's structure, but if a component fulfills additional structural requirements used in more efficient tractability results, we can use these results instead. In particular, this applies to the tractability results for the weak graph distance of \cite{AKITAYA2021101743} and \cite{wgd_walcom_2026}. For example, if a component is spike-free plane and $G_2$ is plane\footnote{In fact, it suffices if $G_2$ restricted to the $\varepsilon$-tubes around all edges of the component is plane}, we can immediately conclude that the component can be placed consistently for the weak graph distance due to \cite[Lemma 7]{AKITAYA2021101743}. 

Hence, (a suitable modification of) \cref{alg:deciding_wgd_using_ri} can be seen as a strict generalization of the mentioned tractability results from \cite{AKITAYA2021101743} and \cite{wgd_walcom_2026}, since we can determine for each connected component of $H_\mathcal{I}$ in isolation, which, if any, of the regularity conditions and  planarity constraints it adheres to, and choose the respective algorithm based on the connected component, defaulting to the fvs-based approach described in \cref{alg:deciding_wgd_using_ri}.

\subparagraph{Using elimination distance instead of a fvs} The elimination distance to a forest defines the number of elimination iterations needed to transform a graph into a forest, where we are allowed to delete one vertex from each connected component in each iteration. Formally, let $\mathcal{F}$ denote the class of all forests and let $G=(V, E)$ be a graph. Then we define the elimination distance to a forest as follows \cite{DBLP:journals/dam/DekkerJ24}:
\begin{equation*}
    \text{ed}_\mathcal{F}(G) = \begin{cases}
        0, & \text{if } G \in \mathcal{F}\\
        \max_{A \text{ c.c. of } G} \{ \text{ed}_\mathcal{F}(A)\}, & \text{if } G \notin \mathcal{F} \text{ has at least two c.c.s}\\
        \min_{v \in V} \{\text{ed}_\mathcal{F}(G[V\backslash\{v\}])\} +1, & \text{if } G \notin \mathcal{F} \text{ has exactly one c.c.}
    \end{cases}
\end{equation*}
The vertices deleted in each iteration can be arranged in a forest structure (which is a tree if the input graph $G$ is connected), the elimination forest (to a forest). The elimination distance (to a forest), i.e., the number of iterations needed, is the depth of this forest plus one.

The idea of this heuristic is to use such an elimination forest instead of a feedback vertex set by choosing the placement for the vertices in a preorder traversal of this forest, only considering the placements chosen for the ancestors of each vertex when placing it. By construction, if two vertices $u$, $v$ of this forest do not belong to the same root-to-leaf path, then they are no longer in the same connected component after their lowest common ancestor has been placed. More specifically, if $D$ is the vertex set of the path from the root to their lowest common ancestor, then $u$ and $v$ are in different connected components of $H_\mathcal{I}[V_\mathcal{I}\backslash D]$ (i.e., $D$ is a vertex cut for $u$ and $v$ in $H_\mathcal{I}$). Thus, we can inductively apply \cref{lem:merge_property_nonblocking_families} to see that we can merge all these nonblocking families into one, even though we only explicitly check whether the families remain nonblocking along each root-to-leaf path. We either obtain a nonblocking family on the vertex set $T$ of the elimination forest, which is a (generally non-minimum) fvs of $H_\mathcal{I}$, or the information that none exists: Because we are placing top-down, we ensure that by \cref{lem:merge_property_nonblocking_families}, the placement choices in each child subtree of some vertex are independent after placing all ancestors. Thus, if some vertex has no placement for which all of its children have a nonblocking family, we may conclude that (at least under the current placement combination for its ancestors, it it has any), none exists. When we find a nonblocking family, \cref{thm:nonblocking_theorem_g1} (f) implies that $\dwsgd(G_1, G_2) \leq \varepsilon$, whereas if there is none, \cref{thm:nonblocking_theorem_g1} (e) implies that $\dwsgd(G_1, G_2) > \varepsilon$.

Since only choices along each root-to-leaf-path are interrelated, this backtracking routine runs in $O^*(\ell^{\text{ed}_\mathcal{F}(H_\mathcal{I})})$ time. Any fvs $\kappa$ can be thought of as an elimination forest that realizes an elimination distance $\leq |\kappa|$. Thus, in general, the elimination distance (to a forest) is at most the size of a minimum fvs. In a $k$-clique, both the elimination distance and the minimum fvs size are $k-2$. Conversely, if we consider a star with $k$ arms and attach a 3-cycle to each arm, the elimination distance to a forest is 2 (by first deleting the center, thereby disconnecting all the 3-cycles, and then deleting one vertex from each 3-cycle in the second iteration), whereas the fvs size would be $k$. Thus, in general, the fvs size can be arbitrarily larger than the elimination distance to a forest, and in our scenario, components may disconnect even further due to the invalidation and truncation steps (cf.\ the first heuristic).

Thus, if we use the elimination distance to a forest instead of an fvs, we may reduce the exponent significantly in some cases. Limitations are that the currently best known FPT algorithm to compute $\text{ed}_\mathcal{F}(G)$ from \cite{DBLP:journals/algorithmica/BulianD17} is not very practical and in particular, less efficient than state-of-the-art fvs algorithms. Moreover, to our knowledge, there is no FPT algorithm in the weighted setting (yet), so this heuristic cannot be easily combined with the second heuristic.

\subsection{Using Spike Deletion Sets for the Weak Graph Distance}
\label{subsec:parameterization_spike_deletion}
Several tractability results in \cite{AKITAYA2021101743} and \cite{wgd_walcom_2026} utilize spike-freeness resp.\ strong spike-freeness. We explain the idea for \cite[Lemma 7]{AKITAYA2021101743}, but similar ideas can be applied to the results in \cite{wgd_walcom_2026}: Let $\mathcal{I}=(H_\mathcal{I}, \mathcal{S}_\mathcal{I}, \mathcal{M}_\mathcal{I})$ be a sound nontrivial edge-consistent weak graph distance instance. If $H_\mathcal{I}$ and $G_2$ are both plane (i.e., planar embedded in $\RR^2$) and $H_\mathcal{I}$ is spike-free, the existence of a weakly valid placement of each vertex implies that $\dwgd(G_1, G_2) \leq \varepsilon$. Their proof utilizes a geometric construction that allows each cycle to be placed outward such that global consistency can be guaranteed. When we have (spiky) plane graphs $H_\mathcal{I}$ and $G_2$ and we exhaustively place a \emph{spike deletion set} $S$, i.e. a set of vertices of $H_\mathcal{I}$ such that $H_\mathcal{I}[V_\mathcal{I} \backslash S]$ is spike-free, after fixing the placements of $S$ and pruning, the results of \cite{AKITAYA2021101743} apply to the remaining graph:
\begin{restatable}{theorem}{fptspikedeletion} \label{thm:spike_deletion_set_fpt}
    Let $\mathcal{I}=(H_\mathcal{I}, \mathcal{S}_\mathcal{I}, \mathcal{M}_\mathcal{I})$ be a sound nontrivial edge-consistent restricted weak graph distance instance such that for the input $(G_1, G_2, \varepsilon)$ to the corresponding canonical instance, $G_1$ and $G_2$ are plane graphs. Further, let $\ell$ be the maximum number of weakly valid placements of a vertex in $\mathcal{I}$, and let $S$ be a spike deletion set for $H_\mathcal{I}$. Then, we can decide in $O(T_\mathcal{I} + m_1\ell^{|S|+1})$ time whether $\dwgd(G_1, G_2) \leq \varepsilon$, where $T_\mathcal{I}$ is the time to construct $\mathcal{I}$.
\end{restatable}
\begin{proof}
    The idea is as follows: There are at most $\ell^{|S|}$ combinations of placements of the vertices in $S$, and $H_\mathcal{I}$ can be placed onto $G_2$ (using the placements from $\mathcal{I}$) iff any such combination of placements allows placing $H_\mathcal{I}[V_\mathcal{I}\backslash S]$ onto $G_2$. Once we have fixed a combination and prune the now-invalid placements of the other vertices using step 3 of \cref{alg:gda}, either there is some vertex that retains no valid placement (in the language of \cref{def:blocking_nonblocking}, this means that this placement family is blocking), or each vertex retains a placement. In the former case, we can immediately discard this combination of placements, since it can never be part of a consistent graph mapping. In the latter case, the vertices of $S$ are now rupture-isolating for the restricted instance, so it suffices to consider the remaining graph $H_\mathcal{I}[V_\mathcal{I} \backslash S]$.

    By assumption, that graph is spike-free plane, and $G_2$ is plane as well. In that setting, the proof of \cite[Lemma 7]{AKITAYA2021101743} constructs so-called ``outer(most) placements'' of each vertex, edge and face. As the names suggest, we always consider a specific face and construct vertex/edge placements such that no other placement of the vertex/edge lies more towards the outside of the considered face. They show that such outer placements can always be constructed, and that each face can be placed outward by concatenating outer placements of its edges. Moreover, by geometric observations, outer placements of adjacent faces have to intersect, and such intersections are necessarily at vertices of $G_2$ due to planarity. Thus, outer placements of adjacent faces can be combined consistently, and this process results in an outer placement of the merged face. Thus, we can iteratively place all faces until the whole graph is placed, and similar arguments hold for paths connecting faces as well as tree-like parts.

    Crucially, the only assumptions that they need are that $G_1$ is spike-free plane, $G_2$ is plane, and that each vertex of $G_1$ has a weakly valid placement. In our scenario, all these assumptions apply to $H_\mathcal{I}[V_\mathcal{I}\backslash S]$ and $G_2$, even though the placements that we consider for the vertices of $H_\mathcal{I}[V_\mathcal{I}\backslash S]$ are just a subset of the placements we would obtain if we tried to decide whether $\dwgd(H_\mathcal{I}[V_\mathcal{I}\backslash S], G_2) \leq \varepsilon$. Thus, the above arguments apply, and there is a partial placement that places the remaining parts onto $G_2$. By construction, this placement is consistent with the current exhaustive choice for $S$, so this encodes a consistent assignment for $\mathcal{I}$. Lastly, by \cref{def:sound_restrictions}, this means that $\dwgd(G_1,G_2) \leq \varepsilon$.
\end{proof}
While efficiently finding optimal spike deletion sets remains an open problem, a larger spike deletion set can be constructed by greedily choosing a vertex of each triple $(u,v,w)$ of vertices that contradict \cref{def:spikefree}.

%% file: sections/conclusion.tex
\section{Conclusion}
We have discussed various improvements for previous decision algorithms for the strong and weak graph distance: The notions of rupture-isolating vertices and edges as well as blocking placements allow restricting and simplifying the instance before running more expensive decision algorithms. We have discussed how to restrict the instances according to these notions in polynomial time, resp.\ FPT time for truncating all rupture-isolating vertices for the strong graph distance, parameterized in the numbers of placements per vertex.

We have further described multiple algorithms to decide the strong and weak graph distance on the remaining restricted instances: Reducing the graph distances to a binary constraint satisfaction problem (CSP) allows applying previous algorithms for CSPs, achieving XP time when parameterized in the treewidth and FPT time when parameterized in both the treewidth and the maximum number of placements of a remaining vertex. A simpler backtracking algorithm based on feedback vertex sets also achieves FPT time when parameterized in the feedback vertex set size and the maximum number of placements. Since the treewidth of any graph is at most its feedback vertex set size plus one, this tractability result is weaker than \cref{thm:wgd_fpt_tw_l}, but we conjecture that it can be improved heuristically. Lastly, we have discussed that by exhaustively placing all vertices of the remaining instance that violate regularity conditions used in previous tractability results (such as spike-freeness), we can incorporate these previous algorithms as efficient deciders and thus, our techniques can be seen as a strict generalization.

Moreover, we have extended previous hardness results: While it was known that approximating $\dwsgd(G_1, G_2) \leq \varepsilon$ remains NP-complete even if $G_2$ has constant size (i.e., paraNP-hard when parameterized in $|G_2|$), we have additionally shown that $\dwsgd(G_1, G_2)$ is W[1]-hard to approximate when parameterized in the size of $G_1$. Further, we have shown that determining whether a vertex is rupture-isolating for the strong graph distance is coNP-complete.

Interesting avenues for future research include experimental evaluation, especially considering the complexity of the remaining instance after our preprocessing for realistic inputs. From a theoretical standpoint, while this work improves on both tractability and intractability results, some cases still remain unsettled, such as the complexity of deciding the weak graph distance of spike-free immersed graphs when parameterized in the numbers of crossings of both graphs, as well as constant-factor approximation in several restricted cases for which exactly deciding them is known to be NP-complete. Moreover, since we have observed in this work that there is a close relation between binary constraint satisfaction problems and graph distance instances, it would be interesting to consider how additional binary CSP terminology translates to graph distance instances, and in particular, if these notions are useful for limiting the complexity of CSPs corresponding to graph distance instances on realistic road networks.